\documentclass[11pt,a4paper]{article}
\usepackage[margin=27mm,top=25mm,bottom=27mm,headheight=15pt]{geometry}
\usepackage[T2A,T1]{fontenc}
\usepackage[utf8]{inputenc}
\usepackage[russian,english]{babel}
\usepackage{microtype}
\usepackage{amsmath,amssymb,amsthm}
\usepackage{graphicx,tikz,xcolor}
\definecolor{ink}{HTML}{153D5A}
\definecolor{link}{HTML}{165477}
\usepackage[unicode,colorlinks,linkcolor=link,citecolor=link,urlcolor=link,hypertexnames=false]{hyperref}
\hypersetup{pdftitle={Activity Assignment with Social Thresholds: Approximability and Asymptotic Exactness},
  pdfauthor={Aleksandr E. Lyakh}}
\newcommand{\probname}[1]{\textnormal{\textsc{#1}}}
\newtheorem{theorem}{Theorem}
\newtheorem{lemma}{Lemma}
\newtheorem{corollary}{Corollary}
\newtheorem{rutheorem}{Теорема}
\newtheorem{rulemma}{Лемма}
\newtheorem{rucorollary}{Следствие}
\theoremstyle{remark}
\newtheorem*{remark}{Remark}
\newtheorem*{ruremark}{Замечание}
\makeatletter
\newcommand{\runningtitle}[2]{%
\def\@oddhead{\small\textcolor{ink}{#1\hfil#2}\rlap{\hspace{-\textwidth}\raisebox{-5pt}{\textcolor{ink!45}{\rule{\textwidth}{.35pt}}}}}%
\def\@oddfoot{\hfil\thepage\hfil}}
\makeatother
\newcommand{\parttitle}[2]{\pdfbookmark[0]{#1}{#2}\thispagestyle{plain}}
\newcommand{\byline}[4]{%
{\large #1\textsuperscript{1,2}\par}\vspace{5pt}
{\small\textsuperscript{1}#2\par\vspace{2pt}
\textsuperscript{2}#3\par\vspace{4pt}
\href{mailto:#4}{\texttt{#4}}\par}}
\newcommand{\articletitle}[1]{{\LARGE\bfseries\color{ink}#1\par}\vspace{10pt}}
\begin{document}
\runningtitle{Activity Assignment with Social Thresholds}{A.~E.~Lyakh}
\parttitle{English version}{english}
\begin{center}
\articletitle{Activity Assignment with Social Thresholds:\\[3pt] Approximability and Asymptotic Exactness}
\byline{Aleksandr E. Lyakh}{Novosibirsk State University, 2 Pirogova Street, 630090 Novosibirsk, Russia}{Federal State Budgetary Institution ``Financial Research Institute'', 3, bldg.~2 Nastasyinsky Lane, 125375 Moscow, Russia}{a.lyakh@g.nsu.ru}
\end{center}
\begin{abstract}
We study a group assignment problem in which a user may join an activity only when a prescribed number of that user's friends join the same activity. On arbitrary graphs, polynomial-time approximation with a fixed constant guarantee is impossible under the standard complexity assumption. On cluster graphs, the problem restricted to each set of a fixed number of activities is solved exactly in polynomial time. The best solution over all such sets attains at least the fraction of the overall optimum given by the ratio of the set size to the total number of activities. This gives an exact algorithm when the total number of activities is fixed. For a single clique with capacities of three, approximation hardness is proved by a direct reduction from bounded three-dimensional matching. We prove hardness in the strong sense for the activity-homogeneous cluster variant with a variable number of activities. For random instances with unit weights and geometric thresholds, we give a deterministic block flow algorithm. We establish conditions for the normalized additive gap to converge to zero in probability and for relative asymptotic exactness when the optimum grows linearly.

\end{abstract}
\begin{center}\small\itshape The English translation was prepared with OpenAI Codex.\\The Russian original starts on page~\pageref{ru-start}.\end{center}

\section*{Introduction}

In many assignment problems, the quality of a solution depends both on
the value of each user--activity pair and on the composition of the groups.
For courses, project teams and joint events, it is natural to assume that
a user will agree to participate if enough acquaintances take part as well.
Such a requirement differs from an ordinary capacity constraint because
the assignments of other participants jointly determine whether a given
participant's assignment is feasible.

One possible application is the formation of research teams. Here the users
are researchers, the activities are research projects or topics, and the
capacities limit team sizes. The weight $w_{ij}$ estimates the contribution
that researcher $i$ is expected to make to a chosen aggregate performance
measure upon joining project $j$. The social threshold specifies the
minimum number of familiar or compatible colleagues on the same team.
For example, I.~N.~Rykova examines the systems that government agencies
use to assess the performance of research organizations. These systems
cover the completion of research projects, publications, staffing and
financial indicators~\cite{Rykova2013}. Approaches to assessing the
effectiveness of research teams are discussed in~\cite{Rykova2014}.
Thus \probname{STAP-CAP} can also serve as an abstract model for assigning
researchers to project teams subject to restrictions on team composition
and size, with an objective that aggregates selected performance measures.

The closest underlying model is the Group Activity Selection Problem
(GASP), in which agents express preferences over pairs consisting of
an activity and a group size~\cite{DarmannEtAl2018Journal}. Under
\emph{increasing approval} preferences, an agent approves an activity
if the total size of the group reaches an individual threshold.
Theorem~5 of~\cite{DarmannEtAl2018Journal} gives an exact polynomial-time
algorithm for general approval preferences when the number of activities
is fixed. The proof enumerates vectors of group sizes and uses a flow
computation to test each vector for feasibility. When the acquaintance
graph is a clique, the social threshold $b_{ij}$ is equivalent to a lower
bound of $b_{ij}+1$ on total group size. In general, only the neighbors
of the user in question count toward the threshold. In addition, the
objective allows arbitrary weights and the activities have capacity
constraints. Upper and lower bounds on group sizes have also been
studied separately in simplified GASP~\cite{DarmannEtAl2022Constraints}.

Several extensions of GASP incorporate a social network. In GASP on
social networks, each assigned group must induce a connected
subgraph~\cite{IgarashiEtAl2017}. Comprehensive Activity Selection
combines activities, acceptable group sizes and explicit friendship
and enmity relations. It requires all of an agent's friends to be present
and all of the agent's enemies to be absent~\cite{EibenEtAl2018}.
In one generalization of GASP, an agent's utility depends on both the
chosen activity and the composition of the group. The agent's valuation
of the activity is augmented by the sum of the agent's valuations of the
other participants~\cite{BiloEtAl2019}. Approximate strategyproof
mechanisms have also been studied for such models~\cite{FlamminiVarricchio2022}.
The parameterized complexity of GASP and its variants with few agent
types is studied in~\cite{GanianEtAl2023}. In the problem studied here,
denoted by \probname{STAP-CAP}, the number of friends imposes a hard
feasibility constraint for each individual, while a separate weight
$w_{ij}$ determines the contribution of the assignment to the objective.

A related line of research concerns partitioning friendship graphs and
forming coalitions of bounded size. In these problems the number of
friends in a group serves as a utility or a fairness
criterion~\cite{LiEtAl2023,LevingerEtAl2024,DeligkasEtAl2025,AgarwalEtAl2025}.
Although these models do not combine named activities, individual social
thresholds and assignment weights, they provide context for comparing
structural and approximation results.

Another related problem is \emph{matching with lower quotas} (MLQ).
Each activity is either closed or admits a number of users between
prescribed lower and upper quotas~\cite{ArulselvanEtAl2018}.
By Theorem~1 of~\cite{ArulselvanEtAl2018}, the special case of MLQ in
which each user has at most two eligible activities and each activity
has at most three potential participants is APX-complete. In particular,
on a complete acquaintance graph with unit weights, capacity $3$ and
thresholds $b_{ij}\in\{2,3\}$, this special case of \probname{STAP-CAP}
can be expressed exactly as MLQ with both quotas equal to $3$.
A threshold of $2$ makes a user--activity pair eligible, whereas a
threshold of $3$ rules it out. We use this connection to put the result
of Section~\ref{sec:apx} in context.

We study the approximability of \probname{STAP-CAP} (\emph{Social Threshold
Activity Placement with Capacity Constraints}). Our first observation
gives a strong lower bound on arbitrary graphs. Even with unit weights,
no polynomial-time approximation algorithm can achieve a fixed constant
factor if $P\ne NP$. We then restrict attention to cluster graphs, which
are disjoint unions of cliques. Exact optimization over any fixed set of
$d$ activities reduces to local maximum-cost flow problems and dynamic
programming. This yields a polynomial-time $d/m$-approximation and an exact
algorithm for a fixed number of activities. In Section~\ref{sec:fixed-activities}
we apply the profile enumeration and flow approach from GASP to weighted
assignments within individual cliques. Dynamic programming combines
local solutions under shared capacities. For a single clique with
capacities of $3$, APX-hardness already follows from the result for
the special case of MLQ described above. In Section~\ref{sec:apx} we
also give a direct L-reduction from \probname{Max-3DM-3} in the notation
of \probname{STAP-CAP}~\cite{ArulselvanEtAl2018,PapadimitriouYannakakis1991,Kann1991}.

We analyze separately the activity-homogeneous cluster variant, in which
each user's weight and threshold are independent of the chosen activity.
Even this variant is strongly NP-hard when the number of activities is
part of the input. Lemma~\ref{lem:block-value} bounds the loss of the
block algorithm for every realization of the thresholds. In the model
of Section~\ref{subsec:probabilistic-model}, with unit weights and the
common lower bound $p_{n,c}\ge p_*>0$ in~\eqref{eq:pstar}, this bound
implies that the normalized additive gap of the adaptive algorithm
converges to zero in probability when $Q_n+m_n=o(n)$. If the optimum
grows linearly with probability tending to one, we also obtain relative
asymptotic exactness.

\section{Problem formulation}\label{sec:model}

Let $I$ be the set of users and $J$ the set of activities, with
$n=|I|$ and $m=|J|$. Let $G=(I,E)$ be an undirected acquaintance graph.
For $i\in I$, write $N(i)$ for the set of neighbors of this user.
Activity $j\in J$ has capacity $S_j\in\mathbb Z_{\ge 0}$. We may assume
without loss of generality that $S_j\le n$, since replacing $S_j$ by
$\min\{S_j,n\}$ leaves the set of feasible assignments unchanged. Each
pair $(i,j)$ has a nonnegative rational weight $w_{ij}$ and an integer
social threshold $b_{ij}\ge 0$.

An assignment consists of pairwise disjoint sets $A_j\subseteq I$ for
all $j\in J$. The remaining users are unassigned.
An assignment is \emph{feasible} if
\[
 |A_j|\le S_j,\qquad
 |N(i)\cap(A_j\setminus\{i\})|\ge b_{ij}
 \quad (j\in J,\ i\in A_j).
\]
The objective is to maximize
\[
 \operatorname{val}(A)=\sum\limits_{j\in J}\sum\limits_{i\in A_j}w_{ij}.
\]
Write $OPT$ for the optimal value of \probname{STAP-CAP}.
An algorithm has guarantee $\rho\in(0,1]$ if $ALG\ge\rho OPT$.

We consider the case in which the acquaintance graph is a disjoint
union of cliques
\[
 G=K_1\sqcup\dots\sqcup K_Q,
\]
where each component $K_c$ is a clique and no edge joins distinct
components. Such a graph is called a \emph{cluster graph}.
If clique $K_c$ contributes to activity $j$ a group of $t$ users, each of
them has exactly $t-1$ friends there. Thus user $i\in K_c$ is eligible
for $j$ in such a group if and only if $t-1\ge b_{ij}$.

We call the cluster variant \emph{activity-homogeneous} if each user
$i$ has parameters $w_i$ and $b_i$ such that for every $j\in J$
\[
 w_{ij}=w_i,\qquad b_{ij}=b_i.
\]

\subsection{An interpretation in terms of research team formation}

In this model of research team formation, the set $I$ represents
researchers, $J$ a portfolio of projects or topics, $S_j$ the maximum
team size, and $w_{ij}$ the estimated contribution of researcher $i$
to the performance of project $j$. The social graph may encode evidence
of compatibility from past coauthorship, participation in the same
research projects or other experience of working together. The
threshold $b_{ij}$ means that a researcher may join the project only
if the team includes at least $b_{ij}$ compatible colleagues.

A cluster graph models a setting in which researchers are organized
into established teams or laboratories with high internal compatibility.
This structure allows the decomposition by cliques in
Section~\ref{sec:fixed-activities}. The objective can thus be viewed
as an aggregate assessment of the resulting portfolio of teams.
All subsequent results concern the abstract problem \probname{STAP-CAP}
and are independent of the choice of performance measures.

\section{Inapproximability on arbitrary graphs}

On arbitrary graphs, hardness arises even with unit weights. Consider
a single activity of capacity $k$ and set $b_i=k-1$ for every user.
Any nonempty feasible assignment must consist of exactly $k$ users who
are pairwise adjacent in the acquaintance graph. They form a clique of
size $k$.

Consequently, $OPT=k$ if and only if the input graph contains a clique
of size $k$, and $OPT=0$ otherwise. A polynomial-time algorithm with
any polynomial-time computable approximation guarantee would therefore
solve \probname{Clique} in polynomial time. This is impossible if
$P\ne NP$.

This observation motivates a restriction on the graph structure.
We next show that cluster graphs allow a meaningful guarantee even
though the problem remains hard.

\section{Exact optimization over a fixed set of activities}\label{sec:fixed-activities}

Fix a set $D=\{j_1,\dots,j_d\}\subseteq J$. Consider the restricted
instance in which users may be assigned only to activities in
$D$. We describe how to solve this instance exactly.

For a clique $K_c$ of size $s_c$ and a vector
$\mathbf t=(t_1,\dots,t_d)\in\mathbb Z_{\ge0}^d$,
$\sum\limits_rt_r\le s_c$, let $h_c^D(\mathbf t)$ denote the maximum value
of an assignment of users from this clique in which activity $j_r$ receives exactly $t_r$
users. We enforce the overall activity capacities when
combining the local solutions. To compute $h_c^D(\mathbf t)$, we solve
a maximum-cost flow problem with lower bounds
(see, for example,~\cite{AhujaEtAl1993}) in the following network.

\begin{enumerate}
\item Add a source $s$ and a sink $t$.
\item For each user $i\in K_c$, add a vertex $u_i$ and an arc
$s\to u_i$ of capacity $1$ and cost $0$.
\item For each activity $j_r\in D$, add a vertex $v_r$ and an arc
$v_r\to t$ with both lower and upper bounds equal to $t_r$ and cost $0$.
\item For each user $i\in K_c$ and each $r\in\{1,\dots,d\}$,
if $t_r-1\ge b_{ij_r}$, add an arc $u_i\to v_r$ of capacity
$1$ and cost $w_{ij_r}$.
\end{enumerate}

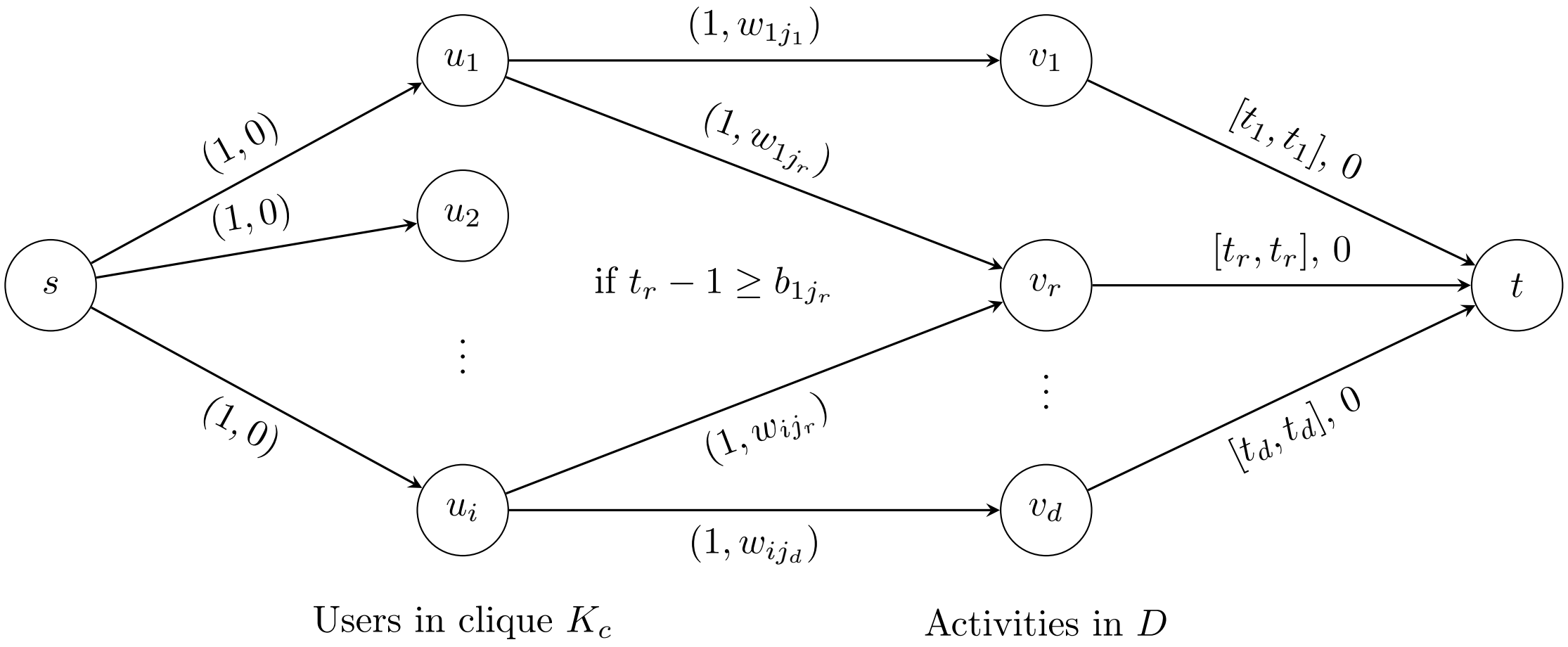
\begin{figure}[htbp]
\centering
\resizebox{0.94\linewidth}{!}{%
\begin{tikzpicture}[x=1cm,y=1cm,vertex/.style={draw,circle,minimum size=8.5mm,inner sep=1pt},
  edge/.style={->,>=stealth,semithick},every node/.style={font=\small}]
\node[vertex] (s) at (0,0) {$s$};
\node[vertex] (u1) at (3.85,2.1) {$u_1$};
\node[vertex] (u2) at (3.85,.65) {$u_2$};
\node at (3.85,-.56) {$\vdots$};
\node[vertex] (ui) at (3.85,-2.1) {$u_i$};
\node[vertex] (v1) at (9.3,2.1) {$v_1$};
\node[vertex] (vr) at (9.3,0) {$v_r$};
\node at (9.3,-.89) {$\vdots$};
\node[vertex] (vd) at (9.3,-2.1) {$v_d$};
\node[vertex] (t) at (13.7,0) {$t$};
\draw[edge] (s) -- node[midway,sloped,above] {$(1,0)$} (u1);
\draw[edge] (s) -- node[midway,sloped,above] {$(1,0)$} (u2);
\draw[edge] (s) -- node[midway,sloped,below] {$(1,0)$} (ui);
\draw[edge] (u1) -- node[midway,above] {$(1,w_{1j_1})$} (v1);
\draw[edge] (u1) -- node[midway,sloped,above] {$(1,w_{1j_r})$} (vr);
\draw[edge] (ui) -- node[midway,sloped,below] {$(1,w_{ij_r})$} (vr);
\draw[edge] (ui) -- node[midway,below] {$(1,w_{ij_d})$} (vd);
\node at (6.2,0) {if $t_r-1\ge b_{1j_r}$};
\draw[edge] (v1) -- node[midway,sloped,above] {$[t_1,t_1],\,0$} (t);
\draw[edge] (vr) -- node[midway,above] {$[t_r,t_r],\,0$} (t);
\draw[edge] (vd) -- node[midway,sloped,below] {$[t_d,t_d],\,0$} (t);
\node at (3.85,-3.15) {Users in clique $K_c$};
\node at (9.3,-3.15) {Activities in $D$};
\end{tikzpicture}}
\caption{Network for computing the local value $h_c^D(t_1,\dots,t_d)$.
The arc $u_i\to v_r$ is present only if the feasibility condition
$t_r-1\ge b_{ij_r}$ holds. The arc labels give the capacity and cost, in that
order. For arcs $v_r\to t$, they give the lower and upper flow bounds and the cost.}
\label{fig:local-flow-network}
\end{figure}

Figure~\ref{fig:local-flow-network} illustrates this network.

If the resulting network admits a feasible flow, we set $h_c^D(\mathbf t)$
equal to the cost of a maximum-cost flow. If no feasible flow
exists, we set $h_c^D(\mathbf t)=-\infty$.

We now combine the local solutions. For $\ell=0,\dots,Q$ and an integer
load vector $\mathbf z=(z_1,\dots,z_d)\in\mathbb Z_{\ge0}^d$, $z_r\le S_{j_r}$, let
$F_\ell^D(\mathbf z)$ denote the maximum value of an assignment of users from the first
$\ell$ cliques with total loads exactly $z_r$. The initial conditions are
\[
 F_0^D(\mathbf0)=0,\qquad F_0^D(\mathbf z)=-\infty\quad(\mathbf z\ne\mathbf0),
\]
and the recurrence is
\[
 F_\ell^D(\mathbf z)=
 \max_{\substack{\mathbf t\in\mathbb Z_{\ge0}^d,\ \mathbf t\le\mathbf z\\
                  \sum\limits_rt_r\le s_\ell}}
 \bigl\{F_{\ell-1}^D(\mathbf z-\mathbf t)+h_\ell^D(\mathbf t)\bigr\}.
\]
In each transition, every coordinate satisfies $0\le t_r\le z_r\le S_{j_r}$.
The desired value is
\begin{equation}\label{eq:vald}
 \operatorname{Val}(D)=
 \max_{0\le z_r\le S_{j_r}} F_Q^D(z_1,\dots,z_d).
\end{equation}

This combination of network flows and dynamic programming yields an exact algorithm for the restricted instance.

\begin{lemma}\label{lem:restricted-exact}
Given a set of activities $D$ with $d=|D|\ge1$, the algorithm
described above finds an optimal solution using
\[
 O_d\bigl(n^{2d}+n^{d+2}\log n\bigr)
\]
arithmetic operations. For fixed $d$, the bit complexity is polynomial
in the input size.
\end{lemma}

\begin{proof}
Fix a clique $K_c$ and a vector $\mathbf t$. In any feasible local
assignment, a user assigned to $j_r$ has exactly
$t_r-1$ friends from the same clique at that activity, so the arc $u_i\to v_r$ exists.
Unit capacities prevent a user from being assigned twice, and the prescribed flow
on $v_r\to t$ ensures a group size of $t_r$. Thus, the assignment
uniquely determines a feasible integral flow whose cost equals the assignment value. Conversely,
an integral flow selects exactly $t_r$ users for each activity
$j_r$. The condition for adding an arc guarantees that each selected user meets the social threshold.
When the lower and upper bounds on the arc flows are integral,
an integral optimal flow exists whenever the flow problem is feasible
(see Section~9.6 in~\cite{AhujaEtAl1993}). Hence we compute $h_c^D(\mathbf t)$
exactly.

We prove the correctness of the dynamic program by induction on $\ell$.
The claim is immediate for $\ell=0$. In any solution for the first $\ell$ cliques,
the last clique contributes a vector $\mathbf t$ and a value of at most
$h_\ell^D(\mathbf t)$, while the remaining cliques have load $\mathbf z-\mathbf t$.
Conversely, the two optimal solutions selected in a transition
involve disjoint cliques, so we can combine them without conflict.
Their loads sum to $\mathbf z$.
Thus, the recurrence is exact, and the maximum in~\eqref{eq:vald} allows all loads
within the capacity limits.

For a single clique, the number of vectors $\mathbf t$ is $\binom{s_c+d}{d}$.
The local network has $N_c=s_c+d+2$ vertices and at most
$M_c=s_c(d+1)+d$ arcs. Equivalently, we can give the arcs $v_r\to t$ capacities
$t_r$ and require a flow of value
$F_c=\sum\limits_{r=1}^d t_r\le s_c$. Any flow of this value
automatically saturates all these arcs. For $F_c=0$, we set $h_c^D(\mathbf0)=0$.
For $F_c>0$, we negate the costs and apply the successive
shortest augmenting path algorithm with potentials. To initialize the potentials,
we temporarily add an auxiliary source with zero-cost arcs to all
vertices of the original network. The initial potentials are the distances from this source.
Since the original network is acyclic, we compute these distances in a single
pass in topological order. For the resulting potentials $\pi$, the reduced costs
$c(u,v)+\pi(u)-\pi(v)$ are nonnegative by the shortest-path
inequalities. Including initialization, the algorithm requires
$O\bigl(F_c(M_c+N_c\log N_c)\bigr)$ arithmetic operations.
We find each shortest path using Dijkstra's algorithm
with potentials and a Fibonacci heap (see Section~9.7
in~\cite{AhujaEtAl1993}). Since the costs
are rational numbers encoded in binary in the input,
the bit lengths of the numbers arising in additions, comparisons, and potential updates
remain polynomial in the input size. Thus, the stated bound on the number of
arithmetic operations also yields polynomial bit complexity for
fixed $d$.

The number of states in a single layer of the dynamic program is at most
$\prod\limits_r(S_{j_r}+1)\le(n+1)^d$. Moreover,
\[
 \sum\limits_{c=1}^Q \binom{s_c+d}{d}=O_d(n^d),
\]
since $\sum\limits_c s_c=n$. Hence the dynamic program examines a total
of $O_d(n^{2d})$ transitions, and computing all local
values $h_c^D(\mathbf t)$ requires $O_d(n^{d+2}\log n)$ arithmetic operations.
We recover the load profile of each clique from the stored predecessors.
To recover the members of each group, it suffices to store the corresponding
optimal integral local flows or to recompute one such flow
for the selected profile of each clique. Recomputing these flows
preserves the same bound on the number of operations.
\end{proof}

When the number of activities is variable, we fix $d$. The algorithm enumerates all
$\binom md$ sets $D\subseteq J$ of cardinality $d$, applies the exact algorithm
described above to each of them, and returns the best assignment found.

\begin{theorem}\label{thm:d-over-m}
For every fixed $d$, $1\le d\le m$, the algorithm described above performs
\[
 O_d\bigl(\binom md\bigl(n^{2d}+n^{d+2}\log n\bigr)\bigr)
\]
arithmetic operations and returns a feasible solution satisfying
\[
 ALG\ge\frac dm OPT.
\]
\end{theorem}

\begin{proof}
For fixed $d$, the algorithm runs in polynomial time by
Lemma~\ref{lem:restricted-exact}. Consider an optimal solution to the original
instance and let $v_j\ge0$ denote the contribution of activity $j$ to its value.
Let $D^\star$ consist of the $d$ activities with the largest contributions. Then
\[
 \sum\limits_{j\in D^\star}v_j\ge\frac dm\sum\limits_{j\in J}v_j=\frac dm OPT.
\]
Remove all assignments to activities outside $D^\star$ from the optimal solution. The groups
at the remaining activities are unchanged, so all capacity constraints and social
thresholds remain satisfied. This gives a feasible solution to the restricted
instance of value $\sum\limits_{j\in D^\star}v_j$. By
Lemma~\ref{lem:restricted-exact}, we have
$\operatorname{Val}(D^\star)\ge\sum\limits_{j\in D^\star}v_j$, and the algorithm selects
the best value over all $D$.
\end{proof}

\begin{corollary}\label{cor:fixed-m}
If the number of activities $m$ is constant, \probname{STAP-CAP} on
cluster graphs can be solved exactly in polynomial time.
\end{corollary}

\begin{proof}
For $m=0$, the empty assignment is optimal. For $m\ge1$, set $d=m$. Then
there is only one set $D=J$, and the guarantee in
Theorem~\ref{thm:d-over-m} is $1$.
\end{proof}

The upper bound for $d=m$ places the problem in XP when parameterized by
$m$. For a single clique with $d=m$ and $S_j=n$ for all $j$, exhaustive enumeration
considers $\binom{n+m}{m}$ profiles. For fixed $m$, this number alone
grows as $n^m/m!$, so the exhaustive enumeration procedure described above
is not fixed-parameter tractable.

\section{APX-hardness on cluster graphs}\label{sec:apx}

For a single clique with unit weights, capacities of $3$ and thresholds in $\{2,3\}$,
the model coincides with unweighted MLQ in which each activity
has lower and upper quotas of $3$. A threshold of $2$ makes a pair eligible,
whereas a threshold of $3$ rules it out. In the proof of Theorem~1 in~\cite{ArulselvanEtAl2018},
both quotas are $3$, each user is eligible for at most two activities,
and each activity has at most three potential participants.
The next hardness bound thus follows
from the known result for MLQ as well. We retain the direct L-reduction from
\probname{Max-3DM-3} to establish the bound within the
\probname{STAP-CAP} model and to make the proof self-contained.

\begin{theorem}\label{thm:apx-hard}
The problem \probname{STAP-CAP} on cluster graphs is APX-hard even if the
social graph is a single clique, all capacities are $3$, all weights are $1$,
and all thresholds belong to $\{2,3\}$.
\end{theorem}

\begin{proof}
We use an L-reduction~\cite{PapadimitriouYannakakis1991} from
\probname{Max-3DM-3}, the APX-hard maximum bounded three-dimensional
matching problem~\cite{Kann1991}. An instance consists of pairwise disjoint
sets $X,Y,Z$ and a family $T\subseteq X\times Y\times Z$ in which each
element occurs in at most three triples. The goal is to select as many
pairwise disjoint triples as possible.

Let $I=X\cup Y\cup Z$ and take the complete graph on $I$. For each triple
$t_j\in T$, introduce an activity $j$ of capacity $3$. All weights are $1$,
and the thresholds are given by
\[
 b_{ij}=\begin{cases}
 2,& i\in t_j,\\
 3,& i\notin t_j.
 \end{cases}
\]
A user with threshold $3$ cannot be assigned to an activity of capacity
$3$. A user with threshold $2$ can only join a group of exactly three users.
Consequently, in any feasible solution, the group assigned to each nonempty activity $j$
consists of precisely the three elements of the triple $t_j$ and thus coincides with $t_j$.
Since each user is assigned at most once, the nonempty activities form
a three-dimensional matching. Conversely, every matching can be realized by assigning
the three elements of each selected triple to the corresponding activity.

Thus the constructed instance $F(\mathcal I)$ satisfies
\begin{equation}\label{eq:scaling}
 OPT_{\mathrm{STAP}}(F(\mathcal I))=3OPT_{\mathrm{3DM}}(\mathcal I),
\end{equation}
and from any feasible assignment $A$ we can extract in polynomial time
a matching $R(A)$ such that
\[
 \operatorname{val}_{\mathrm{STAP}}(A)
 =3\operatorname{val}_{\mathrm{3DM}}(R(A)).
\]
The first condition of an L-reduction holds with $C_1=3$ by
\eqref{eq:scaling}. For the second condition, we have
\[
 OPT_{\mathrm{3DM}}-\operatorname{val}_{\mathrm{3DM}}(R(A))
 =\frac13\bigl(OPT_{\mathrm{STAP}}-
                    \operatorname{val}_{\mathrm{STAP}}(A)\bigr),
\]
so we may take $C_2=1/3$. The reduction runs in polynomial time and preserves
approximability, which proves APX-hardness.
\end{proof}

Theorem~\ref{thm:apx-hard} rules out a PTAS if $P\ne NP$~\cite{AroraEtAl1998}.
The connection with MLQ also yields a bound in terms of the number of activities.

\begin{theorem}\label{thm:mlq-inapprox}
Suppose that $P\ne NP$ and fix $0<\varepsilon<1$. For
\probname{STAP-CAP}, no polynomial-time algorithm can guarantee
$ALG\ge m^{-1+\varepsilon}OPT$ even on a single clique with unit weights
and capacities $S_j=m$ for all activities.
\end{theorem}

\begin{proof}
In the instances used in the proof of Theorem~9 in~\cite{ArulselvanEtAl2018},
both quotas of each activity equal the number of activities $m$. Construct
a clique on the users of the MLQ instance, assign unit weights and set $S_j=m$.
Set $b_{ij}=m-1$ for pairs eligible in MLQ and $b_{ij}=m$ for
all other pairs. In both problems, each nonempty activity must have
exactly $m$ eligible users, and every such group is feasible.
This polynomial-time reduction preserves the number of activities and the value
of the assignment. A guarantee of $m^{-1+\varepsilon}$ would carry over to these
MLQ instances, contradicting Theorem~9.
\end{proof}

By Theorem~\ref{thm:mlq-inapprox}, for fixed $d$ the guarantee
$d/m$ is optimal with respect to the exponent of $m$ on general cluster graphs.

\section{Complexity of the activity-homogeneous variant on cluster graphs}

In the preceding sections, the threshold $b_{ij}$ could depend on the activity.
It is useful to distinguish this general case from the activity-homogeneous variant
introduced in Section~\ref{sec:model}. In this variant, the weight and threshold
of each user are independent of the activity. The feasibility of an assignment
still depends on the capacity of the activity and the composition of the group.

\begin{theorem}\label{thm:homogeneous-hard}
With unit weights, deciding whether there exists a feasible assignment
of all users in the activity-homogeneous variant of
\probname{STAP-CAP} on cluster graphs is strongly NP-complete even when
$\sum\limits_j S_j=n$.
\end{theorem}

\begin{proof}
With unit weights, the value of an assignment equals the number of assigned
users. Hence $OPT=n$ if and only if there exists a feasible assignment
of all users. Such an assignment serves as a certificate
whose completeness and feasibility can be verified in polynomial
time. To prove hardness, we use the strongly NP-complete
problem \probname{3-Partition}~\cite{GareyJohnson1979}. An
instance consists of numbers $a_1,\dots,a_{3r}$ and $B$ satisfying
\[
 \sum\limits_{\ell=1}^{3r}a_\ell=rB,\qquad
 \frac B4<a_\ell<\frac B2.
\]
The goal is to partition the numbers into $r$ triples, each with sum $B$.

For each number $a_\ell$, construct a clique $K(\ell)$ of $a_\ell$ users.
All users in this clique have unit weight and a common threshold
$b_i=a_\ell-1$ independent of the activity. Create $r$ activities
of capacity $B$ each. This gives a total of
\[
 n=\sum\limits_{\ell=1}^{3r}a_\ell=rB=\sum\limits_{j=1}^{r}S_j
\]
users and the same number of places.

If a nonempty subset of clique $K(\ell)$ consisting of $t$
users is assigned to an activity, feasibility for each of these users requires
$t-1\ge a_\ell-1$, that is, $t\ge a_\ell$. Thus either no user in the clique
is assigned to the activity or the entire clique is assigned to it.
The clique cannot be split among several activities. Assigning all users
is therefore equivalent to packing the numbers $a_\ell$ into $r$ bins of capacity $B$.
Since their sum is $rB$, each bin must have a load of exactly
$B$. The inequalities $B/4<a_\ell<B/2$ imply that each bin
contains exactly three numbers. Thus a feasible assignment of all users
exists if and only if the original instance admits a 3-partition.

The problem \probname{3-Partition} remains NP-complete for polynomially bounded
numbers. Thus explicitly constructing $\sum\limits_\ell a_\ell$ users yields
an instance of polynomial size, and the reduction proves strong NP-completeness.
\end{proof}

Theorem~\ref{thm:homogeneous-hard} implies that maximizing the value of an assignment
in the activity-homogeneous variant on cluster graphs is strongly NP-hard for variable $m$.
For fixed $m$, the homogeneous variant is a special case of the general model on cluster
graphs and can still be solved exactly by the algorithm described above.
Theorem~\ref{thm:homogeneous-hard} pinpoints the source of the difficulty.
When the number of activities varies, whole cliques or sufficiently large parts of them
must be packed consistently. The next section shows that on random instances
this discreteness can be handled with a sublinear loss.

\section{The block algorithm and asymptotic guarantees}
\label{sec:asymptotic}

\subsection{Probabilistic model}
\label{subsec:probabilistic-model}

Consider a sequence of activity-homogeneous cluster instances
$\mathcal I_n$, where
\[
 I_n=K_n(1)\sqcup\dots\sqcup K_n(Q_n),\qquad |I_n|=n,
\]
there are $m_n$ activities with capacities $S_{n,1},\dots,S_{n,m_n}$, and all weights
are equal to one. The capacities and clique sizes are specified by arbitrary deterministic
sequences. Only the social thresholds are random. For a user $i\in K_n(c)$, the threshold $b_i$
has a geometric distribution on $\mathbb Z_{\ge0}$ given by
\begin{equation}\label{eq:geometric}
 \Pr\{b_i=t\}=p_{n,c}(1-p_{n,c})^t,\qquad t=0,1,\dots.
\end{equation}
The thresholds of different users may be dependent. We assume
that there exists a fixed rational constant $p_*\in(0,1)$ such that
\begin{equation}\label{eq:pstar}
 p_{n,c}\ge p_*
 \quad\text{for all }n\text{ and }c.
\end{equation}
The logarithmic variant of the algorithm uses the value of $p_*$ to select
the block size. The adaptive variant determines the block size from $n$, $Q_n$, and $m_n$.
Set $\lambda_*=-\ln(1-p_*)>0$. In the logarithmic variant, the block size
is given by
\[
 L_n=\min\{\ell\in\mathbb Z_{\ge1}:(1-p_*)^\ell\le n^{-3}\}.
\]
The value of $L_n$ can be computed in polynomial time using exact rational
comparisons and satisfies $L_n=O(\log n)$.
Each block will contain $L_n$ users. We call a user
\emph{compatible} if $b_i\le L_n-1$. Let
\[
 B_n=\{i\in I_n:b_i\le L_n-1\},\qquad H_n=n-|B_n|
\]
denote the set of compatible users and the number of remaining users, respectively.

This choice of $L_n$ reflects a trade-off. A larger block satisfies more
thresholds, but rounding clique sizes and capacities down to whole numbers of
blocks incurs a loss of order $L_n$ per clique and per activity. A logarithmic
block size keeps the probability of encountering an incompatible user
small and ensures that the total rounding error is sublinear under
condition~\eqref{eq:growth}.
All subsequent deterministic lemmas on feasibility and value hold for any
integer block size $L_n\ge1$.

\subsection{Construction of the algorithm}

For each clique and each activity, set
\begin{equation}\label{eq:block-counts}
 \nu_c=\bigl\lfloor\frac{|K_n(c)\cap B_n|}{L_n}\bigr\rfloor,\qquad
 \mu_j=\bigl\lfloor\frac{S_{n,j}}{L_n}\bigr\rfloor.
\end{equation}
In clique $K_n(c)$, arbitrarily select $\nu_c$ pairwise disjoint
blocks of $L_n$ compatible users each. Leave the remaining users unassigned for now.

A standard maximum flow computation determines the number of blocks
sent from the cliques to the activities. Construct a network with a source $s$, vertices $x_c$ for the cliques,
vertices $y_j$ for the activities, and a sink $t$. Add the arcs
\begin{gather*}
 s\to x_c\quad\text{of capacity }\nu_c,\qquad
 y_j\to t\quad\text{of capacity }\mu_j,\\
 x_c\to y_j\quad\text{of capacity }\min\{\nu_c,\mu_j\}.
\end{gather*}
For each unit of integral flow on the arc $x_c\to y_j$, the algorithm assigns to
activity $j$ one unused block from clique $K_n(c)$. All other
users remain unassigned. Denote the resulting solution by $A^{\rm blk}_n$
and its value by $ALG_n$.

We call this procedure the block flow algorithm.

\begin{lemma}\label{lem:block-feasible}
The algorithm constructs a feasible assignment in time polynomial in the size
of the instance.
\end{lemma}

\begin{proof}
Take an integral maximum flow. Such a flow exists
because all arc capacities are integers. The arc $s\to x_c$ limits
the number of blocks from clique $K_n(c)$ to $\nu_c$. If activity $j$ receives
$q\ge1$ blocks from this clique, each user in these blocks has
$qL_n-1\ge L_n-1$ friends from the same clique at that activity. The user's threshold is at most $L_n-1$,
so the social constraint is satisfied. The flow into $y_j$ is at
most $\mu_j$, so the number of users assigned to the activity is
at most
\[
 L_n\mu_j=L_n\bigl\lfloor\frac{S_{n,j}}{L_n}\bigr\rfloor\le S_{n,j}.
\]
Distinct blocks are disjoint, so no user is assigned twice.
The network has $V_n=Q_n+m_n+2$ vertices and $E_n=Q_nm_n+Q_n+m_n$ arcs.
The running time bound for maximum flow in~\cite{Orlin2013} gives
\[
 O(V_nE_n)=O\bigl((Q_n+m_n)(Q_nm_n+Q_n+m_n)\bigr).
\]
Constructing the network and recovering the blocks require additional polynomial
time, so the entire algorithm runs in time polynomial in the instance size.
\end{proof}

\subsection{Additive and relative guarantees}

Define the total capacity and the rounding remainders by
\begin{equation}\label{eq:remainders}
 \begin{split}
 T_n&=\sum\limits_{j=1}^{m_n}S_{n,j},\\
 C_n&=\sum\limits_{c=1}^{Q_n}\bigl(|K_n(c)\cap B_n|\bmod L_n\bigr),\\
 R_n&=\sum\limits_{j=1}^{m_n}(S_{n,j}\bmod L_n).
 \end{split}
\end{equation}

\begin{lemma}\label{lem:block-value}
For every realization of the thresholds,
\begin{equation}\label{eq:block-value}
 ALG_n=\min\{n-H_n-C_n,\ T_n-R_n\},
\end{equation}
and the additive gap of the algorithm satisfies
\begin{equation}\label{eq:pathwise-gap}
 OPT_n-ALG_n
 \le \max\{H_n+C_n,R_n\}
 \le H_n+(Q_n+m_n)(L_n-1).
\end{equation}
\end{lemma}

\begin{proof}
Equations~\eqref{eq:block-counts} and~\eqref{eq:remainders} imply
\[
 L_n\sum\limits_c\nu_c=n-H_n-C_n,\qquad
 L_n\sum\limits_j\mu_j=T_n-R_n.
\]
The subnetwork between the vertices $x_c$ and $y_j$ is a complete transportation network.
Thus, available blocks can be routed successively to any
activity vertex with unused capacity, and the maximum flow has value
\[
 \min\bigl\{\sum\limits_c\nu_c,\sum\limits_j\mu_j\bigr\}.
\]
Each unit of flow yields exactly $L_n$ assigned users, which
proves~\eqref{eq:block-value}.

On the other hand, no solution can use more than $n$
users or more than $T_n$ places. Hence
$OPT_n\le\min\{n,T_n\}$. For nonnegative $a\le x$ and $b\le y$, we have
\[
 \min\{x,y\}-\min\{a,b\}\le\max\{x-a,y-b\}.
\]
Applying this inequality with
$a=n-H_n-C_n$, $x=n$, $b=T_n-R_n$, $y=T_n$ gives the first bound
in~\eqref{eq:pathwise-gap}. Finally,
$C_n\le Q_n(L_n-1)$ and $R_n\le m_n(L_n-1)$.
\end{proof}

Lemma~\ref{lem:block-value} is deterministic. The probabilistic
model is needed only to control $H_n$.

\begin{theorem}\label{thm:block-whp}
For every $n\ge1$, the block algorithm satisfies the finite-sample bound
\begin{equation}\label{eq:finite-probability}
 \Pr\bigl\{OPT_n-ALG_n\le(Q_n+m_n)(L_n-1)\bigr\}\ge1-n^{-2}.
\end{equation}
If
\begin{equation}\label{eq:growth}
 (Q_n+m_n)\log n=o(n),
\end{equation}
then
\[
 \frac{OPT_n-ALG_n}{n}\xrightarrow{\mathbb P}0.
\]
\end{theorem}

\begin{proof}
For $i\in K_n(c)$, we obtain from~\eqref{eq:geometric} and~\eqref{eq:pstar}
\[
 \Pr\{b_i\ge L_n\}=(1-p_{n,c})^{L_n}
 \le(1-p_*)^{L_n}\le n^{-3}.
\]
The union bound yields
\[
 \Pr\{H_n>0\}\le\sum\limits_{i\in I_n}\Pr\{b_i\ge L_n\}\le n^{-2}.
\]
On the event $H_n=0$, bound~\eqref{eq:pathwise-gap} gives
$OPT_n-ALG_n\le(Q_n+m_n)(L_n-1)$, proving
\eqref{eq:finite-probability}. Since $L_n=O(\log n)$, condition
\eqref{eq:growth} implies $(Q_n+m_n)(L_n-1)=o(n)$. Thus, for every
$\varepsilon>0$ and all sufficiently large $n$,
\[
 \Pr\bigl\{\frac{OPT_n-ALG_n}{n}>\varepsilon\bigr\}\le n^{-2}\longrightarrow0.
\]
\end{proof}

This establishes asymptotic optimality in the additive
sense. To obtain a relative guarantee, it suffices to assume
that for some $c>0$ we have $\Pr\{OPT_n\ge cn\}\to1$.

\begin{corollary}\label{cor:block-relative}
Suppose that~\eqref{eq:growth} holds and that for some $c>0$,
\[
 \Pr\{OPT_n\ge cn\}\longrightarrow1.
\]
Then for every $\varepsilon>0$,
\[
 \Pr\{ALG_n\ge(1-\varepsilon)OPT_n\}\longrightarrow1.
\]
In particular, the condition on the optimum holds if for some $\tau>0$ and
all sufficiently large $n$ we have $T_n\ge\tau n$.
\end{corollary}

\begin{proof}
To prove the first assertion, fix $\varepsilon>0$ and observe that
\[
\begin{aligned}
 \Pr\{ALG_n<(1-\varepsilon)OPT_n\}
 &\le \Pr\{OPT_n<cn\}\\
 &\quad+\Pr\{OPT_n-ALG_n>\varepsilon cn\}\longrightarrow0.
\end{aligned}
\]
Here the convergence follows from Theorem~\ref{thm:block-whp}. To verify the sufficient condition, observe that on
the event $H_n=0$,
formula~\eqref{eq:block-value} and condition~\eqref{eq:growth} give
\[
 ALG_n
 =\min\{n-C_n,T_n-R_n\}
 \ge \min\{n-o(n),\tau n-o(n)\}.
\]
For all sufficiently large $n$, the right-hand side is at least
$\tfrac12\min\{1,\tau\}n$, and $\Pr\{H_n=0\}\ge1-n^{-2}$. Hence
the condition on the optimum holds with $c=\tfrac12\min\{1,\tau\}$.
\end{proof}

\begin{remark}
The algorithm uses no randomization. Once the input is realized, it performs
deterministic rounding and computes a maximum flow. Moreover, the proof of
Theorem~\ref{thm:block-whp} does not use independence of the thresholds. The geometric
distribution can be replaced by any family of distributions satisfying the uniform
exponential bound
$\Pr\{b_i\ge t\}\le e^{-\lambda_*t}$.
\end{remark}

\begin{theorem}\label{thm:block-adaptive}
Let $r_n=Q_n+m_n=o(n)$. Denote by $\widetilde{ALG}_n$
the value of the solution produced by the block algorithm with block size
\[
 \widetilde L_n=
 \max\bigl\{1,\bigl\lceil\sqrt{\frac{n}{r_n}}\bigr\rceil\bigr\}.
\]
Then
\[
 \frac{OPT_n-\widetilde{ALG}_n}{n}\xrightarrow{\mathbb P}0.
\]
If, in addition, for some $c>0$ we have
$\Pr\{OPT_n\ge cn\}\to1$, then for every $\varepsilon>0$,
\[
 \Pr\{\widetilde{ALG}_n\ge(1-\varepsilon)OPT_n\}\longrightarrow1.
\]
\end{theorem}

\begin{proof}
Let $\widetilde H_n$ denote the number of users with thresholds
$b_i\ge\widetilde L_n$. By Lemma~\ref{lem:block-value},
\[
 \frac{OPT_n-\widetilde{ALG}_n}{n}
 \le\frac{\widetilde H_n}{n}+
       \frac{r_n(\widetilde L_n-1)}{n}.
\]
The second term on the right-hand side tends to zero because
\[
 \frac{r_n(\widetilde L_n-1)}{n}
 \le\sqrt{\frac{r_n}{n}}\longrightarrow0.
\]
For the first term, Markov's inequality suffices. The uniform tail bound
on the thresholds implies
\[
 \frac{\mathbb E\widetilde H_n}{n}
 =\frac1n\sum\limits_{i\in I_n}\Pr\{b_i\ge\widetilde L_n\}
 \le e^{-\lambda_*\widetilde L_n}\longrightarrow0,
\]
since $\widetilde L_n\to\infty$. Thus, for every $\varepsilon>0$,
\[
 \Pr\bigl\{\frac{\widetilde H_n}{n}>\varepsilon\bigr\}
 \le\frac{\mathbb E\widetilde H_n}{\varepsilon n}\longrightarrow0.
\]
Both terms in the upper bound converge to zero in probability. The relative guarantee
follows from the bound
\[
\begin{aligned}
 \Pr\{\widetilde{ALG}_n<(1-\varepsilon)OPT_n\}
 &\le \Pr\{OPT_n<cn\}\\
 &\quad+\Pr\{OPT_n-\widetilde{ALG}_n>\varepsilon cn\}\longrightarrow0.
\end{aligned}
\]
\end{proof}

\section{Conclusion}

We obtain the following approximability bounds for group assignment
with social thresholds. On arbitrary social graphs, even with unit
weights, the problem admits no polynomial-time approximation with any
fixed constant factor if $P\ne NP$. On cluster graphs, for fixed $d$,
we can solve the problem exactly in polynomial time for each set of
$d$ activities. The best of these solutions guarantees a fraction
$d/m$ of the optimum. For fixed $m$, choosing $d=m$ gives an exact
algorithm. Theorem~\ref{thm:mlq-inapprox} transfers the bound from
Theorem~9 of~\cite{ArulselvanEtAl2018}. If $P\ne NP$, no polynomial-time
algorithm can achieve the guarantee $m^{-1+\varepsilon}$ for any fixed
$0<\varepsilon<1$ even when $S_j=m$. For a single clique with unit weights,
capacities of $3$ and thresholds in $\{2,3\}$, the model coincides with
the special case of MLQ in which both quotas are three. We give a direct
proof of APX-hardness for this case. Optimization in the activity-homogeneous
variant is strongly NP-hard when $m$ is variable.

The proof of Theorem~5 for GASP in~\cite{DarmannEtAl2018Journal}
enumerates group size vectors and checks feasibility using flows.
Here we solve a weighted maximum-cost flow problem for each profile
within a clique, and a dynamic program combines the profiles of different
cliques under shared capacity constraints.

Lemma~\ref{lem:block-value} bounds the loss of the block algorithm for each
realization of the thresholds. In the model of Section~\ref{subsec:probabilistic-model},
with unit weights and the common lower bound $p_{n,c}\ge p_*>0$
in~\eqref{eq:pstar}, this bound yields probabilistic guarantees even for
dependent thresholds. For logarithmic block size, the additive gap
is at most $(Q_n+m_n)(L_n-1)$ with probability at least $1-n^{-2}$
and is sublinear when $(Q_n+m_n)\log n=o(n)$. An adaptive choice of the
block size makes the normalized gap converge to zero in probability
when $Q_n+m_n=o(n)$. If, for some $c>0$, we have
$\Pr\{OPT_n\ge cn\}\to1$, we also obtain relative asymptotic exactness.

One application of the model is the formation of research teams.
Assignment weights may describe the expected contribution of team members
to selected performance measures, capacities may reflect resource
constraints on team size, and social thresholds may specify minimum
levels of compatibility within a team. This interpretation leaves the
mathematical model unchanged and connects it to the management of
research performance.

\section*{Declarations}
\noindent\textbf{Funding}\quad This work is supported by ongoing institutional funding from Novosibirsk State University. No additional grants to carry out or direct this particular research were obtained.\par
\smallskip
\noindent\textbf{Competing interests}\quad The author declares that he has no conflicts of interest.

\clearpage
\selectlanguage{russian}
\setcounter{section}{0}
\setcounter{equation}{0}
\setcounter{figure}{0}
\runningtitle{\foreignlanguage{russian}{Пороговое назначение на мероприятия}}{\foreignlanguage{russian}{А.~Е.~Лях}}
\parttitle{Русский оригинал}{russian}\phantomsection\label{ru-start}
\begin{center}
\articletitle{Пороговое назначение на мероприятия:\\[3pt] границы аппроксимируемости\\[2pt] и асимптотическая точность}
\byline{Александр Егорович Лях}{Новосибирский государственный университет, ул. Пирогова, 2, 630090 Новосибирск, Россия}{Федеральное государственное бюджетное учреждение «Научно-исследовательский финансовый институт Министерства финансов Российской Федерации», Настасьинский пер., 3, стр.~2, 125375 Москва, Россия}{a.lyakh@g.nsu.ru}
\end{center}
\begin{abstract}
Рассматривается задача группового назначения, в которой участие пользователя допустимо только при наличии на том же мероприятии заданного числа его друзей. На произвольных графах полиномиальная аппроксимация с постоянной гарантией невозможна при стандартном предположении теории сложности. На кластерных графах для каждого набора мероприятий фиксированного размера ограниченная задача решается точно за полиномиальное время. Лучшее из этих решений гарантирует долю общего оптимума, равную отношению размера набора к общему числу мероприятий. При фиксированном общем числе мероприятий получаем точный алгоритм. Для одной клики и вместимостей, равных трём, доказана трудность аппроксимации прямой редукцией из ограниченного трёхмерного паросочетания. Для однородного кластерного варианта при переменном числе мероприятий доказана вычислительная трудность в сильном смысле. Для случайного входа с единичными весами и геометрическими порогами предложен детерминированный блочный потоковый алгоритм. Установлены условия сходимости нормированного аддитивного зазора к нулю по вероятности и относительной асимптотической точности при линейном росте оптимума.

\smallskip
\noindent\textbf{Ключевые слова}\quad групповое назначение, социальный граф, пороговые ограничения, аппроксимационные алгоритмы, динамическое программирование, APX-трудность, случайный вход, асимптотическая точность.
\end{abstract}

\section*{Введение}

Во многих задачах назначения качество решения зависит не только от
индивидуальной ценности пары «пользователь --- мероприятие», но и от состава
формируемых групп. Для учебных активностей, проектных команд и совместных
мероприятий естественно предположить, что пользователь согласится участвовать,
если вместе с ним окажется достаточно знакомых. Такое условие отличается от
обычного ограничения вместимости: допустимость назначения одного участника
определяется одновременно назначениями других участников.

Одной из возможных прикладных интерпретаций такой постановки является
формирование научных проектных коллективов. В этом случае пользователи могут
интерпретироваться как исследователи, мероприятия --- как научные проекты или
темы, вместимости --- как ограничения на размер проектных команд, а вес
$w_{ij}$ --- как оценка ожидаемого вклада исследователя $i$ при включении в
проект $j$ в выбранный агрегированный показатель результативности. Социальный
порог при этом моделирует требование к минимальному числу знакомых или
совместимых коллег в той же команде. И.~Н.~Рыкова анализирует, в частности,
ведомственные системы показателей результативности научных организаций,
включающие выполнение НИР, публикационную активность, кадровые и финансовые
показатели~\cite{ru-Rykova2013}. Подходы к оценке эффективности научных
коллективов рассматриваются в~\cite{ru-Rykova2014}. Поэтому \probname{STAP-CAP} можно также
рассматривать как абстрактную модель распределения исследователей по проектным
группам при ограничениях на состав и размер команд, когда целевая функция
агрегирует выбранные показатели результативности.

Ближайшей исходной моделью является задача выбора групповой активности (GASP),
в которой предпочтения агента задаются по парам «мероприятие --- размер
группы»~\cite{ru-DarmannEtAl2018Journal}. Для возрастающих
(\emph{increasing approval}) предпочтений агент принимает мероприятие, если
полный размер его группы достигает индивидуального порога. Теорема~5
в~\cite{ru-DarmannEtAl2018Journal} даёт точный полиномиальный алгоритм при
фиксированном числе мероприятий для общих предпочтений одобрения. В её
доказательстве перебираются векторы численности групп, а допустимость каждого
вектора проверяется потоком. Если граф знакомств является кликой, социальный
порог $b_{ij}$ эквивалентен нижней границе $b_{ij}+1$ на полный размер группы. В общем случае
порог учитывает не всех участников мероприятия, а только соседей конкретного
пользователя; кроме того, целевая функция содержит произвольные веса, а
мероприятия имеют ограничения по вместимости. Верхние и нижние ограничения на размеры групп
отдельно исследовались в упрощённой GASP~\cite{ru-DarmannEtAl2022Constraints}.

Социальная сеть используется в нескольких расширениях GASP. В сетевой GASP
назначенная группа должна индуцировать связный подграф~\cite{ru-IgarashiEtAl2017}.
Модель Comprehensive Activity Selection совмещает мероприятия, допустимые
размеры групп и явно заданные отношения дружбы и вражды, но требует присутствия
всех друзей агента и отсутствия всех его врагов~\cite{ru-EibenEtAl2018}. В одном из обобщений GASP полезность агента зависит не только от выбранного мероприятия, но и от состава его группы: к оценке мероприятия добавляется сумма индивидуальных оценок остальных участников~\cite{ru-BiloEtAl2019}; для таких моделей изучались также
аппроксимационные стратегически устойчивые механизмы~\cite{ru-FlamminiVarricchio2022}.
Параметризованная сложность GASP и её вариантов при малом числе типов агентов
исследована в~\cite{ru-GanianEtAl2023}. В отличие от этих постановок, в нашей задаче (далее
\probname{STAP-CAP}) число друзей задаёт индивидуальное жёсткое условие
допустимости, а независимый вес $w_{ij}$ определяет вклад назначения в целевую
функцию.

Близкое направление образуют задачи разбиения графа дружбы и формирования
коалиций ограниченного размера. В них число друзей внутри группы используется
как полезность или критерий справедливости
~\cite{ru-LiEtAl2023,ru-LevingerEtAl2024,ru-DeligkasEtAl2025,ru-AgarwalEtAl2025}.
Эти модели не совмещают именованные мероприятия, индивидуальные социальные
пороги и веса назначений, но дают необходимый контекст для сравнения
структурных и аппроксимационных результатов.

Ещё одна близкая постановка --- паросочетания с нижними квотами
(\emph{matching with lower quotas}, MLQ), где каждое мероприятие либо закрыто,
либо принимает число пользователей между заданными нижней и верхней
квотами~\cite{ru-ArulselvanEtAl2018}. По теореме~1 в~\cite{ru-ArulselvanEtAl2018},
частный случай MLQ, в котором у каждого пользователя не более двух допустимых
мероприятий, а у каждого мероприятия не более трёх потенциальных участников,
является APX-полным. В частности, при
полном графе знакомств, единичных весах, вместимости $3$ и порогах
$b_{ij}\in\{2,3\}$ специальный случай \probname{STAP-CAP} имеет точную
интерпретацию как MLQ с нижней и верхней квотами, равными $3$: порог $2$
задаёт допустимую пару «пользователь--мероприятие», а порог $3$ запрещает её.
Эта связь будет использована при позиционировании результата раздела~\ref{ru-sec:apx}.

Мы исследуем задачу \probname{STAP-CAP} (\emph{Social Threshold Activity Placement
with Capacity Constraints}) с точки зрения аппроксимируемости. Первое наблюдение
даёт сильную нижнюю границу для произвольного графа: уже при единичных весах
задача не допускает полиномиальной аппроксимации с фиксированным постоянным
коэффициентом при $P\ne NP$. Затем мы ограничиваемся кластерными графами,
то есть дизъюнктными объединениями клик. Точная оптимизация на любом фиксированном
наборе из $d$ мероприятий сводится к локальным задачам о потоке максимальной стоимости и
динамическому программированию. Отсюда получаются полиномиальное $d/m$-приближение и точный
алгоритм при фиксированном числе мероприятий. В разделе~\ref{ru-sec:fixed-activities}
перебор профилей и потоковый подход из GASP применяются к взвешенным
назначениям внутри отдельных клик, а динамическое программирование согласует
локальные решения при общих вместимостях. Для одной клики и вместимостей $3$
соответствующая APX-трудность уже следует из результата для указанного случая MLQ.
В разделе~\ref{ru-sec:apx} мы дополнительно приводим прямую L-редукцию из
\probname{Max-3DM-3} непосредственно в обозначениях \probname{STAP-CAP}
~\cite{ru-ArulselvanEtAl2018,ru-PapadimitriouYannakakis1991,ru-Kann1991}.

Отдельно анализируется однородный по мероприятиям кластерный вариант, в котором вес и
порог пользователя не зависят от выбранного мероприятия. Даже этот вариант сильно NP-труден при
переменном числе мероприятий. Лемма~\ref{ru-lem:block-value} ограничивает
потери блочного алгоритма для каждой реализации порогов. В модели
подраздела~\ref{ru-subsec:probabilistic-model} с единичными весами и общей
нижней границей $p_{n,c}\ge p_*>0$ из~\eqref{ru-eq:pstar} эта оценка даёт
сходимость нормированного аддитивного зазора адаптивного алгоритма к нулю
по вероятности при $Q_n+m_n=o(n)$. При линейном росте оптимума с
вероятностью, стремящейся к единице, достигается также относительная
асимптотическая точность.

\section{Постановка задачи}\label{ru-sec:model}

Пусть $I$ --- множество пользователей, $J$ --- множество мероприятий,
$n=|I|$, $m=|J|$, а $G=(I,E)$ --- неориентированный граф знакомств. Для
$i\in I$ обозначим через $N(i)$ множество его соседей. Мероприятие $j\in J$
имеет вместимость $S_j\in\mathbb Z_{\ge 0}$. Без ограничения общности будем
считать, что $S_j\le n$: замена $S_j$ на $\min\{S_j,n\}$ не изменяет множество
допустимых назначений. Для каждой пары $(i,j)$ заданы неотрицательный
рациональный вес $w_{ij}$ и целочисленный социальный порог $b_{ij}\ge 0$.

Назначение задаётся попарно непересекающимися множествами $A_j\subseteq I$
для всех $j\in J$. Остальные пользователи остаются неназначенными.
Назначение \emph{допустимо}, если
\[
 |A_j|\le S_j,\qquad
 |N(i)\cap(A_j\setminus\{i\})|\ge b_{ij}
 \quad (j\in J,\ i\in A_j).
\]
Требуется максимизировать
\[
 \operatorname{val}(A)=\sum\limits_{j\in J}\sum\limits_{i\in A_j}w_{ij}.
\]
Обозначим оптимальное значение задачи \probname{STAP-CAP} через $OPT$.
Алгоритм имеет гарантию $\rho\in(0,1]$, если $ALG\ge\rho OPT$.

В статье рассматривается случай, когда граф знакомств дизъюнктивное объединение клик
\[
 G=K_1\sqcup\dots\sqcup K_Q,
\]
где каждая компонента $K_c$ является кликой, а между различными компонентами
рёбер нет. Такой граф называется \emph{кластерным}. Если из клики $K_c$ на
мероприятие $j$ назначено $t$ пользователей, то каждый из них имеет там ровно
$t-1$ друзей. Поэтому пользователь $i\in K_c$ допустим на $j$ в такой группе
тогда и только тогда, когда $t-1\ge b_{ij}$.

Кластерный вариант назовём \emph{однородным по мероприятиям}, если для каждого
пользователя $i$ существуют параметры $w_i$ и $b_i$, такие что для всех $j\in J$
\[
 w_{ij}=w_i,\qquad b_{ij}=b_i.
\]

\subsection{Интерпретация для формирования научных коллективов}

Приведённая постановка допускает интерпретацию как задача формирования научных проектных групп. Множество $I$ можно трактовать как исследователей, $J$ --- как портфель проектов или тем, $S_j$ --- как предельный размер команды, а $w_{ij}$ --- как оценку вклада исследователя $i$ в результативность проекта $j$. Социальный граф при этом может кодировать подтверждённую совместимость: предшествующее соавторство, участие в общих НИР или опыт совместной работы. Порог $b_{ij}$ означает, что включение исследователя в проект считается допустимым только при наличии в той же команде не менее $b_{ij}$ совместимых с ним коллег.

Кластерный граф соответствует ситуации, когда исследователи разбиты на устойчивые коллективы или лаборатории с высокой внутренней совместимостью. Эта структура позволяет использовать декомпозицию по кликам в разделе~\ref{ru-sec:fixed-activities}. Таким образом, целевая функция может рассматриваться как агрегированная оценка сформированного портфеля команд, однако все дальнейшие результаты формулируются для абстрактной задачи \probname{STAP-CAP} и не зависят от конкретного выбора показателей результативности.

\section{Неаппроксимируемость на произвольных графах}

На произвольных графах трудность возникает уже при единичных весах.
Рассмотрим одно мероприятие вместимости $k$ и положим
$b_i=k-1$ для всех пользователей. Тогда любое непустое допустимое назначение
должно состоять ровно из $k$ пользователей, попарно соединённых рёбрами графа
знакомств, то есть образовывать клику размера $k$.

Следовательно, $OPT=k$ тогда и только тогда, когда исходный граф содержит клику
размера $k$, и $OPT=0$ в противном случае. Поэтому существование
полиномиального алгоритма с любым полиномиально вычислимым коэффициентом аппроксимации
позволило бы за полиномиальное время решать задачу \probname{Clique}. При
$P\ne NP$ это невозможно.

Это наблюдение мотивирует ограничение структуры графа. Далее показывается, что
для кластерных графов появляется содержательная гарантия, хотя сама задача
остаётся трудной.

\section{Точная оптимизация на фиксированном наборе мероприятий}\label{ru-sec:fixed-activities}

Зафиксируем множество $D=\{j_1,\dots,j_d\}\subseteq J$. Рассмотрим ограниченный
пример, в котором назначать пользователей разрешено только на мероприятия из
$D$. Опишем его точное решение.

Для клики $K_c$ размера $s_c$ и вектора
$\mathbf t=(t_1,\dots,t_d)\in\mathbb Z_{\ge0}^d$,
$\sum\limits_rt_r\le s_c$, обозначим через $h_c^D(\mathbf t)$ максимальную ценность
назначения пользователей этой клики, при котором на $j_r$ попадает ровно $t_r$
пользователей. Общие вместимости мероприятий учитываются при объединении
локальных решений. Значение $h_c^D(\mathbf t)$ вычисляется как решение задачи
о допустимом потоке максимальной стоимости с нижними границами
(см., например,~\cite{ru-AhujaEtAl1993}) в следующей сети.

\begin{enumerate}
\item Добавляются исток $s$ и сток $t$.
\item Для каждого пользователя $i\in K_c$ добавляется вершина $u_i$ и дуга
$s\to u_i$ пропускной способности $1$ и стоимости $0$.
\item Для каждого мероприятия $j_r\in D$ добавляется вершина $v_r$ и дуга
$v_r\to t$ с нижней и верхней границами, равными $t_r$, и стоимостью $0$.
\item Для каждого пользователя $i\in K_c$ и каждого $r\in\{1,\dots,d\}$,
если $t_r-1\ge b_{ij_r}$, добавляется дуга $u_i\to v_r$ пропускной способности
$1$ и стоимости $w_{ij_r}$.
\end{enumerate}

\begin{figure}[htbp]
\centering
\includegraphics[width=0.94\textwidth]{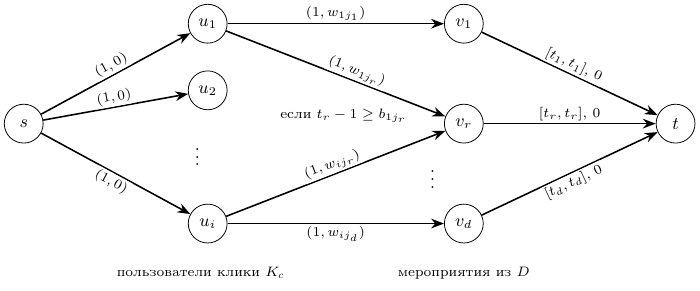}
\caption{Сеть для вычисления локального значения $h_c^D(t_1,\dots,t_d)$.
Дуга $u_i\to v_r$ проводится только при выполнении условия допустимости
$t_r-1\ge b_{ij_r}$. На дугах указаны соответственно пропускная способность и
стоимость; для дуг $v_r\to t$ указаны нижняя и верхняя границы потока и стоимость.}
\label{ru-fig:local-flow-network}
\end{figure}

Для наглядности эта сеть изображена на рис.~\ref{ru-fig:local-flow-network}.

Если в построенной сети существует допустимый поток, то $h_c^D(\mathbf t)$
полагается равным стоимости потока максимальной стоимости. Если допустимого
потока не существует, то $h_c^D(\mathbf t)=-\infty$.

Теперь склеим локальные решения. Для $\ell=0,\dots,Q$ и целочисленного вектора
загрузок $\mathbf z=(z_1,\dots,z_d)\in\mathbb Z_{\ge0}^d$, $z_r\le S_{j_r}$, пусть
$F_\ell^D(\mathbf z)$ --- максимальная ценность назначения пользователей первых
$\ell$ клик с точными суммарными загрузками $z_r$. Начальные условия имеют вид
\[
 F_0^D(\mathbf0)=0,\qquad F_0^D(\mathbf z)=-\infty\quad(\mathbf z\ne\mathbf0),
\]
а переход --- вид
\[
 F_\ell^D(\mathbf z)=
 \max_{\substack{\mathbf t\in\mathbb Z_{\ge0}^d,\ \mathbf t\le\mathbf z\\
                  \sum\limits_rt_r\le s_\ell}}
 \bigl\{F_{\ell-1}^D(\mathbf z-\mathbf t)+h_\ell^D(\mathbf t)\bigr\}.
\]
В переходе для каждой координаты выполнено $0\le t_r\le z_r\le S_{j_r}$.
Искомое значение равно
\begin{equation}\label{ru-eq:vald}
 \operatorname{Val}(D)=
 \max_{0\le z_r\le S_{j_r}} F_Q^D(z_1,\dots,z_d).
\end{equation}

Описанная потоково-динамическая процедура задаёт точный алгоритм для ограниченного примера.

\begin{rulemma}\label{ru-lem:restricted-exact}
Пусть задано множество мероприятий $D$, где $d=|D|\ge1$. Тогда описанный
алгоритм находит оптимальное решение за
\[
 O_d\bigl(n^{2d}+n^{d+2}\log n\bigr)
\]
арифметических операций. При фиксированном $d$ битовое время полиномиально
по размеру входа.
\end{rulemma}

\begin{proof}
Зафиксируем клику $K_c$ и вектор $\mathbf t$. В любом допустимом локальном
назначении пользователь, отправленный на $j_r$, имеет внутри своей клики ровно
$t_r-1$ друзей, поэтому ему соответствует дуга $u_i\to v_r$. Единичные
пропускные способности запрещают назначить пользователя дважды, а точный поток
через $v_r\to t$ обеспечивает размер $t_r$. Таким образом, назначение
однозначно задаёт целочисленный допустимый поток той же стоимости. Обратно,
целочисленный поток задаёт выбор ровно $t_r$ пользователей для каждого
$j_r$; условие существования дуги гарантирует их пороговую допустимость.
При целочисленных нижних и верхних границах пропускных способностей
существует целочисленный оптимальный поток, если задача о потоке допустима
(см. разд.~9.6 в~\cite{ru-AhujaEtAl1993}). Следовательно, $h_c^D(\mathbf t)$
вычисляется точно.

Докажем корректность динамического программирования индукцией по $\ell$.
Утверждение очевидно для $\ell=0$. В любом решении для первых $\ell$ клик
последняя клика вносит некоторый вектор $\mathbf t$ и ценность не более
$h_\ell^D(\mathbf t)$, а остальные клики имеют загрузку $\mathbf z-\mathbf t$.
В обратную сторону два
оптимальных решения, выбранных в переходе, используют непересекающиеся клики и
потому объединяются без конфликта; их загрузки складываются в $\mathbf z$.
Следовательно, переход точен, а максимум~\eqref{ru-eq:vald} разрешает любые загрузки
в пределах вместимостей.

Для одной клики число векторов $\mathbf t$ равно $\binom{s_c+d}{d}$.
Локальная сеть содержит $N_c=s_c+d+2$ вершин и не более
$M_c=s_c(d+1)+d$ дуг. Эквивалентно дуги $v_r\to t$ можно снабдить пропускными способностями
$t_r$ и потребовать поток величины
$F_c=\sum\limits_{r=1}^d t_r\le s_c$; при такой величине потока все эти дуги
автоматически насыщаются. При $F_c=0$ полагаем $h_c^D(\mathbf0)=0$.
При $F_c>0$ меняем знаки стоимостей и применяем алгоритм последовательных
кратчайших увеличивающих путей с потенциалами. Для инициализации потенциалов
временно добавляем вспомогательный исток с дугами нулевой стоимости во все
вершины исходной сети. Начальные потенциалы равны расстояниям от этого истока,
которые вычисляются за один проход в топологическом порядке, так как исходная
сеть ациклична. Для потенциалов $\pi$ приведённые стоимости
$c(u,v)+\pi(u)-\pi(v)$ неотрицательны по неравенствам для кратчайших
расстояний. С учётом инициализации требуется
$O\bigl(F_c(M_c+N_c\log N_c)\bigr)$ арифметических операций.
Здесь используется поиск кратчайшего пути алгоритмом
Дейкстры с потенциалами и кучей Фибоначчи (см. разд.~9.7
в~\cite{ru-AhujaEtAl1993}). Поскольку
стоимости являются рациональными числами, заданными во входе в двоичной записи,
длины чисел, возникающих при сложении, сравнении и обновлении потенциалов,
остаются полиномиальными по размеру входа. Поэтому указанная оценка числа
арифметических операций также даёт полиномиальную битовую сложность при
фиксированном $d$.

Число состояний одного слоя динамического программирования не превосходит
$\prod\limits_r(S_{j_r}+1)\le(n+1)^d$. Кроме того,
\[
 \sum\limits_{c=1}^Q \binom{s_c+d}{d}=O_d(n^d),
\]
поскольку $\sum\limits_c s_c=n$. Поэтому суммарное число проверяемых переходов
динамического программирования равно $O_d(n^{2d})$, а вычисление всех локальных
значений $h_c^D(\mathbf t)$ требует $O_d(n^{d+2}\log n)$ арифметических операций.
По сохранённым предшественникам восстанавливаем профиль загрузки каждой клики.
Для восстановления состава групп достаточно сохранить соответствующие
целочисленные оптимальные локальные потоки или повторно вычислить по одному
такому потоку для выбранного профиля каждой клики. Повторное вычисление
укладывается в ту же оценку числа операций.
\end{proof}

При переменном числе мероприятий зафиксируем $d$. Алгоритм перебирает все
$\binom md$ множеств $D\subseteq J$ мощности $d$, для каждого из них применяет
точный алгоритм предыдущего пункта и возвращает лучшее найденное назначение.

\begin{rutheorem}\label{ru-thm:d-over-m}
Для каждого фиксированного $d$, $1\le d\le m$, описанный алгоритм выполняет
\[
 O_d\bigl(\binom md\bigl(n^{2d}+n^{d+2}\log n\bigr)\bigr)
\]
арифметических операций и возвращает допустимое решение
\[
 ALG\ge\frac dm OPT.
\]
\end{rutheorem}

\begin{proof}
Полиномиальность при фиксированном $d$ следует из
леммы~\ref{ru-lem:restricted-exact}. Рассмотрим оптимальное решение исходного
примера и обозначим через $v_j\ge0$ вклад мероприятия $j$ в его ценность.
Пусть $D^\star$ состоит из $d$ мероприятий с наибольшими вкладами. Тогда
\[
 \sum\limits_{j\in D^\star}v_j\ge\frac dm\sum\limits_{j\in J}v_j=\frac dm OPT.
\]
Удалим из оптимального решения назначения на мероприятия вне $D^\star$. Группы
на оставшихся мероприятиях не меняются, поэтому все вместимости и социальные
пороги по-прежнему выполнены. Получено допустимое решение ограниченного
примера ценности $\sum\limits_{j\in D^\star}v_j$. По
лемме~\ref{ru-lem:restricted-exact} имеем
$\operatorname{Val}(D^\star)\ge\sum\limits_{j\in D^\star}v_j$, а алгоритм выбирает
лучшее значение по всем $D$.
\end{proof}

\begin{rucorollary}\label{ru-cor:fixed-m}
Если число мероприятий $m$ является константой, задача \probname{STAP-CAP} на
кластерных графах точно решается за полиномиальное время.
\end{rucorollary}

\begin{proof}
При $m=0$ оптимально пустое назначение. При $m\ge1$ положим $d=m$. Тогда
существует единственное множество $D=J$, а гарантия
теоремы~\ref{ru-thm:d-over-m} равна $1$.
\end{proof}

Верхняя оценка при $d=m$ устанавливает принадлежность задачи классу XP по
параметру $m$. Для одной клики при $d=m$ и $S_j=n$ для всех $j$ полный перебор
рассматривает $\binom{n+m}{m}$ профилей. Уже это число при фиксированном $m$
растёт как $n^m/m!$, поэтому описанный полный перебор не является
фиксированно-параметрическим.

\section{APX-трудность кластерного случая}\label{ru-sec:apx}

Для одной клики, единичных весов, вместимостей $3$ и порогов из $\{2,3\}$ модель совпадает с
невзвешенной задачей MLQ, в которой каждое мероприятие
имеет нижнюю и верхнюю квоты, равные $3$: порог $2$ задаёт допустимую пару, а
порог $3$ запрещает её. В доказательстве теоремы~1 в~\cite{ru-ArulselvanEtAl2018}
обе квоты равны $3$, у каждого пользователя не более двух допустимых
мероприятий, а у каждого мероприятия не более трёх потенциальных участников.
Поэтому следующая граница трудности также следует
из известного результата для MLQ. Мы сохраняем прямую L-редукцию из
\probname{Max-3DM-3}, чтобы зафиксировать эту границу непосредственно в модели
\probname{STAP-CAP} и сделать доказательство самодостаточным.

\begin{rutheorem}\label{ru-thm:apx-hard}
Задача \probname{STAP-CAP} на кластерных графах APX-трудна, даже если граф
знакомств является одной кликой, все вместимости равны $3$, все веса равны $1$,
а пороги принадлежат множеству $\{2,3\}$.
\end{rutheorem}

\begin{proof}
Используем L-сводимость~\cite{ru-PapadimitriouYannakakis1991} из
\probname{Max-3DM-3}, APX-трудной задачи максимального ограниченного трёхмерного
паросочетания~\cite{ru-Kann1991}. Её пример задаётся попарно непересекающимися
множествами $X,Y,Z$ и семейством $T\subseteq X\times Y\times Z$, причём каждый
элемент встречается не более чем в трёх тройках. Требуется выбрать наибольшее
число попарно непересекающихся троек.

Положим $I=X\cup Y\cup Z$ и возьмём полный граф на $I$. Каждой тройке
$t_j\in T$ сопоставим мероприятие $j$ вместимости $3$. Все веса равны $1$, а
пороги задаются как
\[
 b_{ij}=\begin{cases}
 2,& i\in t_j,\\
 3,& i\notin t_j.
 \end{cases}
\]
Пользователь с порогом $3$ не может быть назначен на мероприятие вместимости
$3$. Пользователь с порогом $2$ допустим только в группе ровно из трёх человек.
Следовательно, любое непустое мероприятие $j$ в допустимом решении содержит
ровно три элемента тройки $t_j$, то есть совпадает с $t_j$. Поскольку
пользователь назначается не более одного раза, непустые мероприятия образуют
трёхмерное паросочетание. Обратно, каждое паросочетание реализуется назначением
трёх элементов каждой выбранной тройки на соответствующее мероприятие.

Таким образом, для построенного примера $F(\mathcal I)$ выполнено
\begin{equation}\label{ru-eq:scaling}
 OPT_{\mathrm{STAP}}(F(\mathcal I))=3OPT_{\mathrm{3DM}}(\mathcal I),
\end{equation}
а из любого допустимого назначения $A$ за полиномиальное время извлекается
паросочетание $R(A)$, причём
\[
 \operatorname{val}_{\mathrm{STAP}}(A)
 =3\operatorname{val}_{\mathrm{3DM}}(R(A)).
\]
Первое условие L-редукции выполняется с $C_1=3$ благодаря
\eqref{ru-eq:scaling}. Для второго условия имеем
\[
 OPT_{\mathrm{3DM}}-\operatorname{val}_{\mathrm{3DM}}(R(A))
 =\frac13\bigl(OPT_{\mathrm{STAP}}-
                    \operatorname{val}_{\mathrm{STAP}}(A)\bigr),
\]
то есть можно взять $C_2=1/3$. Сведение полиномиально и сохраняет
аппроксимируемость, что доказывает APX-трудность.
\end{proof}

Теорема~\ref{ru-thm:apx-hard} исключает PTAS при $P\ne NP$~\cite{ru-AroraEtAl1998}.
Связь с MLQ даёт также границу по числу мероприятий.

\begin{rutheorem}\label{ru-thm:mlq-inapprox}
Пусть $P\ne NP$ и $0<\varepsilon<1$ фиксировано. Для задачи
\probname{STAP-CAP} не существует полиномиального алгоритма с гарантией
$ALG\ge m^{-1+\varepsilon}OPT$ даже на одной клике с единичными весами
и вместимостями $S_j=m$ для всех мероприятий.
\end{rutheorem}

\begin{proof}
В примерах из доказательства теоремы~9 в~\cite{ru-ArulselvanEtAl2018}
обе квоты каждого мероприятия равны числу мероприятий $m$. Построим
клику на пользователях MLQ, зададим единичные веса и $S_j=m$.
Положим $b_{ij}=m-1$ для допустимых в MLQ пар и $b_{ij}=m$ для
остальных. В обеих задачах непустое мероприятие должно содержать
ровно $m$ допустимых пользователей, и любая такая группа допустима.
Это полиномиальное сведение сохраняет число мероприятий и ценность
назначения. Гарантия $m^{-1+\varepsilon}$ перенеслась бы на эти примеры
MLQ, что противоречит теореме~9.
\end{proof}

По теореме~\ref{ru-thm:mlq-inapprox}, при фиксированном $d$ гарантия
$d/m$ оптимальна по показателю степени $m$ в общем кластерном случае.

\section{Сложность однородного кластерного варианта}

В предыдущих разделах порог $b_{ij}$ мог зависеть от мероприятия. Полезно
отделить этот общий случай от однородного по мероприятиям варианта, введённого в
разделе~\ref{ru-sec:model}. В этом варианте вес и порог пользователя не зависят
от мероприятия. Допустимость назначения по-прежнему определяется
вместимостью мероприятия и составом группы.

\begin{rutheorem}\label{ru-thm:homogeneous-hard}
При единичных весах задача проверки существования допустимого назначения
всех пользователей в однородном по мероприятиям кластерном варианте
задачи \probname{STAP-CAP} сильно NP-полна даже при
$\sum\limits_j S_j=n$.
\end{rutheorem}

\begin{proof}
При единичных весах ценность назначения равна числу назначенных
пользователей. Поэтому $OPT=n$ тогда и только тогда, когда существует
допустимое назначение всех пользователей. Такое назначение служит
сертификатом, полнота и допустимость которого проверяются за полиномиальное
время. Для доказательства трудности используем
в сильном смысле NP-полную задачу \probname{3-Partition}~\cite{ru-GareyJohnson1979}. Её
пример содержит числа $a_1,\dots,a_{3r}$ и $B$, для которых
\[
 \sum\limits_{\ell=1}^{3r}a_\ell=rB,\qquad
 \frac B4<a_\ell<\frac B2.
\]
Требуется разбить числа на $r$ троек с суммой $B$ в каждой.

Для каждого числа $a_\ell$ создадим клику $K(\ell)$ из $a_\ell$ пользователей.
Все пользователи этой клики имеют единичный вес и общий порог
$b_i=a_\ell-1$, не зависящий от мероприятия. Создадим $r$ мероприятий
вместимости $B$. Всего получено
\[
 n=\sum\limits_{\ell=1}^{3r}a_\ell=rB=\sum\limits_{j=1}^{r}S_j
\]
пользователей и мест.

Если на некоторое мероприятие назначена непустая часть клики $K(\ell)$ из $t$
пользователей, то допустимость каждого из них требует
$t-1\ge a_\ell-1$, то есть $t\ge a_\ell$. Следовательно, клика либо не
используется на мероприятии, либо назначается туда целиком; разделить её между
несколькими мероприятиями невозможно. Поэтому назначение всех пользователей
эквивалентно упаковке чисел $a_\ell$ в $r$ контейнеров вместимости $B$.
Поскольку их общая сумма равна $rB$, каждый контейнер должен иметь точную
загрузку $B$. Неравенства $B/4<a_\ell<B/2$ означают, что в каждом контейнере
ровно три числа. Тем самым допустимое назначение всех пользователей
существует тогда и только тогда, когда исходный пример допускает 3-разбиение.

Задача \probname{3-Partition} остаётся NP-полной при полиномиально ограниченных
числах. Поэтому явное создание $\sum\limits_\ell a_\ell$ пользователей имеет
полиномиальный размер, и редукция доказывает сильную NP-полноту.
\end{proof}

Из теоремы~\ref{ru-thm:homogeneous-hard} следует сильная NP-трудность
максимизации ценности в однородном кластерном варианте при переменном $m$.
При фиксированном $m$ однородный вариант, как частный случай общей кластерной
модели, всё же точно решается описанным выше алгоритмом.
Теорема~\ref{ru-thm:homogeneous-hard} локализует источник трудности: при переменном
числе мероприятий необходимо согласованно упаковать целые клики или достаточно
крупные их части. В следующем разделе показывается, что на случайном входе эту
дискретность можно контролировать сублинейной потерей.

\section{Блочный алгоритм и асимптотические гарантии}
\label{ru-sec:asymptotic}

\subsection{Вероятностная модель}
\label{ru-subsec:probabilistic-model}

Рассмотрим последовательность однородных кластерных примеров
$\mathcal I_n$, где
\[
 I_n=K_n(1)\sqcup\dots\sqcup K_n(Q_n),\qquad |I_n|=n,
\]
имеется $m_n$ мероприятий вместимостей $S_{n,1},\dots,S_{n,m_n}$, а все веса
равны единице. Вместимости и размеры клик задаются произвольными детерминированными
последовательностями; случайными считаются только социальные пороги. Для пользователя $i\in K_n(c)$ порог $b_i$
имеет геометрическое распределение на $\mathbb Z_{\ge0}$:
\begin{equation}\label{ru-eq:geometric}
 \Pr\{b_i=t\}=p_{n,c}(1-p_{n,c})^t,\qquad t=0,1,\dots.
\end{equation}
Пороги различных пользователей могут быть зависимыми. Предполагается,
что существует фиксированная рациональная постоянная $p_*\in(0,1)$, для которой
\begin{equation}\label{ru-eq:pstar}
 p_{n,c}\ge p_*
 \quad\text{для всех }n\text{ и }c.
\end{equation}
Логарифмический вариант алгоритма использует значение $p_*$ для выбора
размера блока. Адаптивный вариант определяет размер блока по $n$, $Q_n$ и $m_n$.
Положим $\lambda_*=-\ln(1-p_*)>0$. В логарифмическом варианте размер блока
задаётся формулой
\[
 L_n=\min\{\ell\in\mathbb Z_{\ge1}:(1-p_*)^\ell\le n^{-3}\}.
\]
Величина $L_n$ вычисляется точными рациональными сравнениями за полиномиальное
время и удовлетворяет $L_n=O(\log n)$.
Число $L_n$ будет размером одного блока. Пользователя назовём
\emph{совместимым}, если $b_i\le L_n-1$. Пусть
\[
 B_n=\{i\in I_n:b_i\le L_n-1\},\qquad H_n=n-|B_n|
\]
--- соответственно множество совместимых и число остальных пользователей.

Такой выбор $L_n$ отражает компромисс. Большой блок удовлетворяет большему
числу порогов, однако округление размеров клик и вместимостей до целого числа
блоков создаёт потери порядка $L_n$ на каждую клику и мероприятие. Логарифмический
размер блока позволяет сделать вероятность появления несовместимого пользователя
малой и обеспечивает сублинейную суммарную ошибку округления при выполнении
условия~\eqref{ru-eq:growth}.
Все последующие детерминированные леммы о допустимости и ценности остаются верными для любого
целого размера блока $L_n\ge1$.

\subsection{Построение алгоритма}

Для каждой клики и каждого мероприятия положим
\begin{equation}\label{ru-eq:block-counts}
 \nu_c=\bigl\lfloor\frac{|K_n(c)\cap B_n|}{L_n}\bigr\rfloor,\qquad
 \mu_j=\bigl\lfloor\frac{S_{n,j}}{L_n}\bigr\rfloor.
\end{equation}
В клике $K_n(c)$ произвольным образом выделим $\nu_c$ попарно непересекающихся
блоков по $L_n$ совместимых пользователей; остаток пока не назначается.

Количество блоков, отправляемых из клик на мероприятия, определяется обычным
максимальным потоком. Построим сеть с истоком $s$, вершинами $x_c$ для клик,
вершинами $y_j$ для мероприятий и стоком $t$. Добавим дуги
\begin{gather*}
 s\to x_c\quad\text{вместимости }\nu_c,\qquad
 y_j\to t\quad\text{вместимости }\mu_j,\\
 x_c\to y_j\quad\text{вместимости }\min\{\nu_c,\mu_j\}.
\end{gather*}
Для каждой целой единицы потока по дуге $x_c\to y_j$ алгоритм назначает на
мероприятие $j$ один ещё не использованный блок клики $K_n(c)$. Все остальные
пользователи остаются неназначенными. Назовём полученное решение $A^{\rm blk}_n$
и обозначим его ценность через $ALG_n$.

Полученную процедуру будем называть блочным потоковым алгоритмом.

\begin{rulemma}\label{ru-lem:block-feasible}
Алгоритм строит допустимое назначение за время, полиномиальное от размера
примера.
\end{rulemma}

\begin{proof}
Возьмём максимальный поток с целыми значениями. Такой поток существует,
поскольку все ёмкости дуг целочисленны. Дуга $s\to x_c$ ограничивает
число блоков из клики $K_n(c)$ величиной $\nu_c$. Если на мероприятие $j$ из этой
клики отправлено $q\ge1$ блоков, каждый назначенный пользователь имеет там
$qL_n-1\ge L_n-1$ друзей из той же клики. Его порог не превосходит $L_n-1$,
поэтому социальное ограничение выполнено. Входящая в $y_j$ величина потока не
превосходит $\mu_j$, откуда число назначенных на мероприятие пользователей не
больше
\[
 L_n\mu_j=L_n\bigl\lfloor\frac{S_{n,j}}{L_n}\bigr\rfloor\le S_{n,j}.
\]
Различные блоки не пересекаются, поэтому пользователь не назначается дважды.
Сеть содержит $V_n=Q_n+m_n+2$ вершин и $E_n=Q_nm_n+Q_n+m_n$ дуг.
Оценка времени поиска максимального потока из~\cite{ru-Orlin2013} даёт
\[
 O(V_nE_n)=O\bigl((Q_n+m_n)(Q_nm_n+Q_n+m_n)\bigr).
\]
Построение сети и восстановление блоков требуют дополнительно полиномиального
времени, поэтому весь алгоритм полиномиален по размеру примера.
\end{proof}

\subsection{Аддитивная и относительная гарантии}

Введём суммарную вместимость и остатки округления:
\begin{equation}\label{ru-eq:remainders}
 \begin{split}
 T_n&=\sum\limits_{j=1}^{m_n}S_{n,j},\\
 C_n&=\sum\limits_{c=1}^{Q_n}\bigl(|K_n(c)\cap B_n|\bmod L_n\bigr),\\
 R_n&=\sum\limits_{j=1}^{m_n}(S_{n,j}\bmod L_n).
 \end{split}
\end{equation}

\begin{rulemma}\label{ru-lem:block-value}
Для каждой реализации порогов
\begin{equation}\label{ru-eq:block-value}
 ALG_n=\min\{n-H_n-C_n,\ T_n-R_n\},
\end{equation}
а его аддитивный зазор удовлетворяет
\begin{equation}\label{ru-eq:pathwise-gap}
 OPT_n-ALG_n
 \le \max\{H_n+C_n,R_n\}
 \le H_n+(Q_n+m_n)(L_n-1).
\end{equation}
\end{rulemma}

\begin{proof}
Из~\eqref{ru-eq:block-counts} и~\eqref{ru-eq:remainders} следуют равенства
\[
 L_n\sum\limits_c\nu_c=n-H_n-C_n,\qquad
 L_n\sum\limits_j\mu_j=T_n-R_n.
\]
Подсеть между вершинами $x_c$ и $y_j$ является полной транспортной сетью.
Поэтому любой доступный запас блоков можно последовательно направлять в любую
ещё не заполненную вершину мероприятия, и максимальный поток имеет значение
\[
 \min\bigl\{\sum\limits_c\nu_c,\sum\limits_j\mu_j\bigr\}.
\]
Каждая единица потока даёт ровно $L_n$ назначенных пользователей, что
доказывает~\eqref{ru-eq:block-value}.

С другой стороны, ни одно решение не может использовать больше $n$
пользователей и больше $T_n$ мест, следовательно,
$OPT_n\le\min\{n,T_n\}$. Для неотрицательных $a\le x$ и $b\le y$ верно
\[
 \min\{x,y\}-\min\{a,b\}\le\max\{x-a,y-b\}.
\]
Применяя это неравенство к
$a=n-H_n-C_n$, $x=n$, $b=T_n-R_n$, $y=T_n$, получаем первую оценку
в~\eqref{ru-eq:pathwise-gap}. Наконец,
$C_n\le Q_n(L_n-1)$ и $R_n\le m_n(L_n-1)$.
\end{proof}

Лемма~\ref{ru-lem:block-value} носит детерминированный характер. Вероятностная
модель нужна только для контроля $H_n$.

\begin{rutheorem}\label{ru-thm:block-whp}
Для каждого $n\ge1$ блочный алгоритм удовлетворяет конечной оценке
\begin{equation}\label{ru-eq:finite-probability}
 \Pr\bigl\{OPT_n-ALG_n\le(Q_n+m_n)(L_n-1)\bigr\}\ge1-n^{-2}.
\end{equation}
Если
\begin{equation}\label{ru-eq:growth}
 (Q_n+m_n)\log n=o(n),
\end{equation}
то
\[
 \frac{OPT_n-ALG_n}{n}\xrightarrow{\mathbb P}0.
\]
\end{rutheorem}

\begin{proof}
Для $i\in K_n(c)$ из~\eqref{ru-eq:geometric} и~\eqref{ru-eq:pstar} получаем
\[
 \Pr\{b_i\ge L_n\}=(1-p_{n,c})^{L_n}
 \le(1-p_*)^{L_n}\le n^{-3}.
\]
По неравенству объединения
\[
 \Pr\{H_n>0\}\le\sum\limits_{i\in I_n}\Pr\{b_i\ge L_n\}\le n^{-2}.
\]
На событии $H_n=0$ оценка~\eqref{ru-eq:pathwise-gap} даёт
$OPT_n-ALG_n\le(Q_n+m_n)(L_n-1)$, что доказывает
\eqref{ru-eq:finite-probability}. Поскольку $L_n=O(\log n)$, из
\eqref{ru-eq:growth} следует $(Q_n+m_n)(L_n-1)=o(n)$. Поэтому для любого
$\varepsilon>0$ при всех достаточно больших $n$
\[
 \Pr\bigl\{\frac{OPT_n-ALG_n}{n}>\varepsilon\bigr\}\le n^{-2}\longrightarrow0.
\]
\end{proof}

Последний вывод устанавливает асимптотическую оптимальность в аддитивном
смысле. Для перехода к относительной гарантии достаточно предположить,
что для некоторого $c>0$ выполнено $\Pr\{OPT_n\ge cn\}\to1$.

\begin{rucorollary}\label{ru-cor:block-relative}
Пусть выполнено~\eqref{ru-eq:growth} и для некоторого $c>0$
\[
 \Pr\{OPT_n\ge cn\}\longrightarrow1.
\]
Тогда для каждого $\varepsilon>0$
\[
 \Pr\{ALG_n\ge(1-\varepsilon)OPT_n\}\longrightarrow1.
\]
В частности, условие на оптимум выполнено, если для некоторого $\tau>0$ при
всех достаточно больших $n$ имеем $T_n\ge\tau n$.
\end{rucorollary}

\begin{proof}
Для первой части при каждом $\varepsilon>0$ имеем
\[
\begin{aligned}
 \Pr\{ALG_n<(1-\varepsilon)OPT_n\}
 &\le \Pr\{OPT_n<cn\}\\
 &\quad+\Pr\{OPT_n-ALG_n>\varepsilon cn\}\longrightarrow0.
\end{aligned}
\]
по теореме~\ref{ru-thm:block-whp}. Для достаточного условия заметим, что на
событии $H_n=0$
формула~\eqref{ru-eq:block-value} и условие~\eqref{ru-eq:growth} дают
\[
 ALG_n
 =\min\{n-C_n,T_n-R_n\}
 \ge \min\{n-o(n),\tau n-o(n)\}.
\]
Для всех достаточно больших $n$ правая часть не меньше
$\tfrac12\min\{1,\tau\}n$, а $\Pr\{H_n=0\}\ge1-n^{-2}$. Следовательно,
условие на оптимум выполнено с $c=\tfrac12\min\{1,\tau\}$.
\end{proof}

\begin{ruremark}
Алгоритм не является рандомизированным: после реализации входа он выполняет
детерминированное округление и максимальный поток. Более того, в доказательстве
теоремы~\ref{ru-thm:block-whp} не использована независимость порогов. Геометрическое
распределение можно заменить любым семейством распределений с равномерной
экспоненциальной оценкой
$\Pr\{b_i\ge t\}\le e^{-\lambda_*t}$.
\end{ruremark}

\begin{rutheorem}\label{ru-thm:block-adaptive}
Пусть $r_n=Q_n+m_n=o(n)$. Обозначим через $\widetilde{ALG}_n$
ценность решения блочного алгоритма с размером блока
\[
 \widetilde L_n=
 \max\bigl\{1,\bigl\lceil\sqrt{\frac{n}{r_n}}\bigr\rceil\bigr\}.
\]
Тогда
\[
 \frac{OPT_n-\widetilde{ALG}_n}{n}\xrightarrow{\mathbb P}0.
\]
Если дополнительно для некоторого $c>0$ выполнено
$\Pr\{OPT_n\ge cn\}\to1$, то для каждого $\varepsilon>0$
\[
 \Pr\{\widetilde{ALG}_n\ge(1-\varepsilon)OPT_n\}\longrightarrow1.
\]
\end{rutheorem}

\begin{proof}
Пусть $\widetilde H_n$ --- число пользователей с порогами
$b_i\ge\widetilde L_n$. По лемме~\ref{ru-lem:block-value}
\[
 \frac{OPT_n-\widetilde{ALG}_n}{n}
 \le\frac{\widetilde H_n}{n}+
       \frac{r_n(\widetilde L_n-1)}{n}.
\]
Вторая часть правой стороны стремится к нулю, поскольку
\[
 \frac{r_n(\widetilde L_n-1)}{n}
 \le\sqrt{\frac{r_n}{n}}\longrightarrow0.
\]
Для первой части достаточно неравенства Маркова. Равномерная хвостовая оценка
порогов влечёт
\[
 \frac{\mathbb E\widetilde H_n}{n}
 =\frac1n\sum\limits_{i\in I_n}\Pr\{b_i\ge\widetilde L_n\}
 \le e^{-\lambda_*\widetilde L_n}\longrightarrow0,
\]
так как $\widetilde L_n\to\infty$. Поэтому для каждого $\varepsilon>0$
\[
 \Pr\bigl\{\frac{\widetilde H_n}{n}>\varepsilon\bigr\}
 \le\frac{\mathbb E\widetilde H_n}{\varepsilon n}\longrightarrow0.
\]
Обе части верхней оценки сходятся к нулю по вероятности. Относительная гарантия
следует из оценки
\[
\begin{aligned}
 \Pr\{\widetilde{ALG}_n<(1-\varepsilon)OPT_n\}
 &\le \Pr\{OPT_n<cn\}\\
 &\quad+\Pr\{OPT_n-\widetilde{ALG}_n>\varepsilon cn\}\longrightarrow0.
\end{aligned}
\]
\end{proof}

\section{Заключение}

Для пороговой задачи группового назначения получена следующая граница
аппроксимируемости. На произвольных социальных графах уже при единичных весах задача не допускает
полиномиальной аппроксимации с любым фиксированным постоянным коэффициентом,
если $P\ne NP$. На кластерных графах при фиксированном $d$ задача для каждого
набора из $d$ мероприятий решается точно за полиномиальное время.
Лучшее из этих решений даёт гарантию $d/m$. При фиксированном $m$ выбор
$d=m$ даёт точный алгоритм. Теорема~\ref{ru-thm:mlq-inapprox} переносит границу
из теоремы~9 в~\cite{ru-ArulselvanEtAl2018}. При $P\ne NP$ гарантия
$m^{-1+\varepsilon}$ невозможна за полиномиальное время для любого
фиксированного $0<\varepsilon<1$ уже при $S_j=m$.
Для одной клики, единичных весов, вместимостей $3$ и
порогов из $\{2,3\}$ модель совпадает с частным случаем MLQ с обеими
квотами, равными трём. Для этого случая в статье дано прямое доказательство
APX-трудности. Оптимизация в однородном по мероприятиям варианте сильно
NP-трудна при переменном $m$.

Перебор векторов численности и проверка потоком используются в теореме~5
для GASP~\cite{ru-DarmannEtAl2018Journal}. Здесь для каждого профиля внутри
клики решается взвешенная задача о потоке максимальной стоимости, а
динамическая программа согласует профили разных клик при общих вместимостях.

Лемма~\ref{ru-lem:block-value} ограничивает потери для каждой реализации
порогов. В модели подраздела~\ref{ru-subsec:probabilistic-model} с единичными
весами и общей нижней границей $p_{n,c}\ge p_*>0$ из~\eqref{ru-eq:pstar} эта
оценка даёт вероятностные гарантии, в том числе при зависимых порогах.
При логарифмическом размере блока аддитивный зазор не превышает
$(Q_n+m_n)(L_n-1)$ с вероятностью не менее $1-n^{-2}$ и сублинеен при
$(Q_n+m_n)\log n=o(n)$. Адаптивный выбор размера блока при
$Q_n+m_n=o(n)$ даёт сходимость нормированного зазора к нулю по
вероятности. Если для некоторого $c>0$ выполнено
$\Pr\{OPT_n\ge cn\}\to1$, достигается также относительная
асимптотическая точность.

С прикладной точки зрения полученная постановка допускает интерпретацию в
задачах формирования научных проектных коллективов: веса назначений могут
задавать ожидаемый вклад участников в выбранные показатели результативности,
вместимости --- ресурсные ограничения проектов, а социальные пороги ---
требования к минимальному уровню внутренней совместимости команды. Такая
интерпретация не меняет математической модели и позволяет связать её с задачами
управления результативностью научно-исследовательской деятельности.

\section*{Сведения об исследовании}
\noindent\textbf{Финансирование}\quad Исследование выполнено за~счёт бюджета Новосибирского государственного университета. Дополнительных грантов на~проведение или руководство этим исследованием получено не~было.\par
\smallskip
\noindent\textbf{Конфликт интересов}\quad Автор заявляет, что у~него нет конфликта интересов.

\selectlanguage{russian}

\end{document}